\let\OriginalKernelLabel\label
\documentclass[aps,pre,reprint,amsmath,amssymb,superscriptaddress,
  floatfix,nofootinbib,longbibliography]{revtex4-2}
\usepackage{bm,graphicx,etoolbox}
\makeatletter
\IfFormatAtLeastTF{2023-06-01}{\let\label\OriginalKernelLabel
  \let\ltx@label\OriginalKernelLabel
}{}
\patchcmd{\@bibdataout@aps}{author="08"}{author="48"}{}{}
\makeatother
\usepackage{xcolor,tikz,siunitx,booktabs}
\usepackage[stretch=25,shrink=20]{microtype}
\definecolor{refblue}{RGB}{0,0,255}
\usepackage[colorlinks=true,allcolors=refblue]{hyperref}
\hypersetup{pdftitle={Performance limits of simultaneous three-terminal heat pumps},
 pdfauthor={Xiaojie Sheng, Yingying Hu, Zhongmin Liu, Zhuolin Ye}}
\newcommand{\JXNU}{\affiliation{School of Physics, Jiangxi Normal University, Nanchang 330022, China}}
\newcommand{\NCHU}{\affiliation{Key Laboratory of Opto-Electronic Information Science and Technology of Jiangxi Province, Nanchang Hangkong University, Nanchang 330063, China}}
\newcommand{\M}{\mathcal M}
\newcommand{\rev}{\mathrm{rev}}
\newcommand{\dd}{\mathrm{d}}
\newcommand{\ord}{\mathcal O}
\newcommand{\ep}{\epsilon}
\newcommand{\pstar}{p^*}
\newcommand{\emax}{\eta_{\max}}
\newcommand{\emin}{\eta_{\min}}
\newcommand{\hpmax}{\ep_{\max}}
\begin{document}

\NewCommandCopy{\papercite}{\cite}
\RenewDocumentCommand{\cite}{o o m}{{\color{refblue}\IfNoValueTF{#1}{\papercite{#3}}{\IfNoValueTF{#2}{\papercite[#1]{#3}}{\papercite[#1][#2]{#3}}}}}
\let\papereqref\eqref
\renewcommand{\eqref}[1]{{\color{refblue}\papereqref{#1}}}
\title{Performance limits of simultaneous three-terminal heat pumps}
\author{Xiaojie Sheng}\JXNU
\author{Yingying Hu}\NCHU
\author{Zhuolin Ye}\email{zhuolinye@foxmail.com}\JXNU

\begin{abstract}
We determine the maximum coefficient of performance (COP) at a
prescribed heating load for a heat engine and a heat pump
operating simultaneously at equal mean work rates. In configuration A
they share the cold reservoir and only the pump heats the
intermediate reservoir. In B both machines heat the intermediate
reservoir. In C they share the hot reservoir and only the engine
supplies the load. Without direct heating, the maximum COP in A
is the product of the optimal engine efficiency and pump COP.
In B and C the optimum switches from the most to the least
efficient engine setting at the matched positive power as the load crosses
a threshold. For low-dissipation cycles the maximum COP
decreases strictly with load. At fixed machine parameters B
attains the highest COP at every common load, with a possible tie with C
at zero work. In B the engine efficiency at maximum power between
the hot and cold reservoirs determines when the pump stops at
maximum load. Just below this critical intermediate temperature,
the excess over the zero-work load grows quadratically with the
temperature difference and the COP rises linearly above unity.
The COP gain scales as the square root of the fractional excess
load, with the same coefficient as for a fractional load
reduction at criticality.
\end{abstract}

\maketitle

\section{Introduction}\label{sec:intro}

A heat engine can drive a heat pump to transfer heat from a
cold environment to a space at an intermediate temperature \cite{Jaynes2003,Badescu2006}.
The heating load is the heat delivered to the space per unit
time. How much heat must the two machines draw from the hot
source for a specified load? The ratio of this load to the net
heat current drawn from the source defines the coefficient of
performance (COP). Its reversible value depends only on
the three temperatures. At finite rates it also depends on
where the engine rejects heat and where the pump delivers it.

For a single heat engine, the low-dissipation (LD) model relates
the entropy generated during each isothermal contact to its
duration \cite{Esposito2010}. The resulting trade-off can be
described by maximizing the efficiency at prescribed power or
by bounding the power at prescribed efficiency
\cite{Holubec2016,Ma2018,Zhai2026}. Near maximum power the
efficiency gain can scale as the square root of the power loss
\cite{Holubec2016}. A refrigerator can exhibit a linear gain
when maximum cooling power occurs at a boundary
\cite{Holubec2020}. An LD heat pump presents a further
distinction. Its heating rate has no finite upper bound if the
work input is unrestricted \cite{Ye2022}. A finite engine
driving the pump limits the available power, but the engine
itself can contribute to the heating load.

An engine and a pump can share the cold, intermediate, or
hot reservoir \cite{Chen1989,Guo2020,Li2021}. Their performance
depends on thermal resistances \cite{Davis1994} and the allocation
of heat exchanger area \cite{ChenArea1994,ChenLoad1997}.
For a system that recovers engine heat, Dentice D'Accadia
et al.~\cite{Accadia1997} found that maximum heating occurs
at an engine efficiency below that at maximum power. They also
described a zero-work limit in which engine heat alone supplies
the load. Chen and Andresen \cite{ChenAndresen1995} optimized
the area allocation at each heating rate in an endoreversible
model. They found that the optimal COP decreases with heating
rate per unit area and excluded the low-efficiency branch
from their recommended operating range.

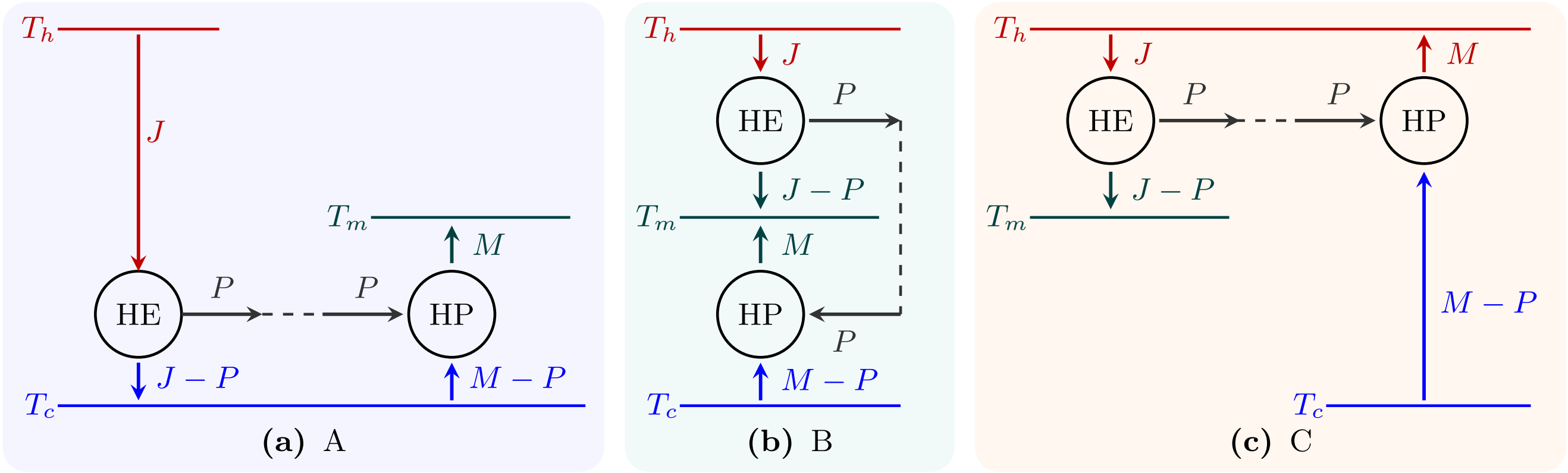
\begin{figure*}[t]
\centering
\resizebox{.97\textwidth}{!}{\begin{tikzpicture}[font=\small]
\begin{scope}[thick,xshift=-6.3535cm,yshift=0,scale=0.55]
\fill[blue!4,rounded corners=2.5mm] (0.48,-4.73) rectangle (11.65,4);
    \draw[thick,red!75!black] (1.5,3.5) -- (4.5,3.5);
    \draw[thick,blue] (1.5,-3.5) -- (11.3,-3.5);
    \draw(1.7,-3.5) node[left,blue] {$T_{c}$};
    \draw(1.7,3.5) node[left,red!75!black] {$T_{h}$};
    \draw[thick] (3,-1.8) circle(0.8cm);
    \node at (3,-1.8) {HE};
    \draw[line width=1pt,red!75!black,-stealth] (3,3.4) -- (3,-1);
    \draw[line width=1pt,blue,-stealth] (3,-2.7) -- (3,-3.4);
    \draw(2.9,1.6) node[right,red!75!black] {$J$};
    \draw(3.09,-3) node[right,blue] {$J-P$};
    \draw(4.1,-1.3) node[right,black!80] {$P$};
    \draw[line width=1pt,black!80,-stealth] (3.8,-1.8)--(5.3,-1.8);
    \draw[thick,black!80,dashed] (5.3,-1.8)--(6.4,-1.8);
    \node at (6.065,-4.20) {\textbf{(a)}\enspace A};
\end{scope}
\begin{scope}[thick,xshift=-3.1535cm,yshift=0cm,scale=0.55]
    \draw[thick,teal!52!black] (1.5,0) -- (5.2,0);
    \draw(1.7,0) node[left,teal!52!black] {$T_{m}$};
    \draw[thick] (3,-1.8) circle(0.8cm);
    \node at (3,-1.8) {HP};
    \draw[line width=1pt,teal!52!black,-stealth] (3,-0.85)--(3,-0.15);
    \draw[line width=1pt,blue,-stealth] (3,-3.4)--(3,-2.7);
    \draw(3.15,-0.5) node[right,teal!52!black] {$M$};
    \draw(3.09,-3) node[right,blue] {$M-P$};
    \draw(0.96,-1.3) node[right,black!80] {$P$};
    \draw[line width=1pt,black!80,-stealth] (0.6,-1.8)--(2.1,-1.8);
\end{scope}
\begin{scope}[thick,xshift=0cm,yshift=0cm,scale=0.55]
\fill[teal!5,rounded corners=2.5mm] (0.48,-4.73) rectangle (6.6,4);
    \draw[thick,teal!52!black] (1.5,0) -- (5.2,0);
    \draw[thick,red!75!black] (1.5,3.5) -- (5.6,3.5);
    \draw[thick,blue] (1.5,-3.5) -- (5.6,-3.5);
    \draw(1.7,0) node[left,teal!52!black] {$T_{m}$};
    \draw(1.7,3.5) node[left,red!75!black] {$T_{h}$};
    \draw(1.7,-3.5) node[left,blue] {$T_{c}$};
    \draw[thick] (3,1.8) circle(0.8cm);
    \draw[thick] (3,-1.8) circle(0.8cm);
    \node at (3,1.8) {HE};
    \node at (3,-1.8) {HP};
    \draw[line width=1pt,red!75!black,-stealth] (3,3.4) -- (3,2.7);
    \draw[line width=1pt,teal!52!black,-stealth] (3,0.85) -- (3,0.15);
    \draw[line width=1pt,blue,-stealth] (3,-3.4) -- (3,-2.7);
    \draw[line width=1pt,teal!52!black,-stealth] (3,-0.85) -- (3,-0.15);
    \draw(3.15,3.04) node[right,red!75!black] {$J$};
    \draw(3.15,0.5) node[right,teal!52!black] {$J-P$};
    \draw(3.15,-3.04) node[right,blue] {$M-P$};
    \draw(3.15,-0.5) node[right,teal!52!black] {$M$};
    \draw[line width=1pt,black!80,-stealth] (3.9,1.8) -- (5.6,1.8);
    \draw[line width=1pt,black!80,-stealth] (5.6,-1.8) -- (3.9,-1.8);
    \draw[thick,black!80,dashed] (5.6,1.8) -- (5.6,-1.8);
    \draw(4.1,2.3) node[right,black!80] {$P$};
    \draw(4.1,-2.3) node[right,black!80] {$P$};
    \node at (3.54,-4.20) {\textbf{(b)}\enspace B};
\end{scope}
\begin{scope}[thick,xshift=3.576cm,yshift=0,scale=0.55]
    \fill[orange!6,rounded corners=2.5mm] (0.48,-4.73) rectangle (11.46,4);
    \draw[thick,red!75!black] (1.5,3.5) -- (10.8,3.5);
    \draw[thick,blue] (7,-3.5) -- (10.8,-3.5);
    \draw[thick,teal!52!black] (1.5,0) -- (5.2,0);
    \draw(7.2,-3.5) node[left,blue] {$T_{c}$};
    \draw(1.7,3.5) node[left,red!75!black] {$T_{h}$};
    \draw(1.7,0) node[left,teal!52!black] {$T_{m}$};
    \draw[thick] (3,1.8) circle(0.8cm);
    \node at (3,1.8) {HE};
    \draw[line width=1pt,red!75!black,-stealth] (3,3.4) -- (3,2.7);
    \draw[line width=1pt,teal!52!black,-stealth] (3,0.85) -- (3,0.15);
    \draw(3.18,3.05) node[right,red!75!black] {$J$};
    \draw(3.15,0.5) node[right,teal!52!black] {$J-P$};
    \draw(4.1,2.3) node[right,black!80] {$P$};
    \draw[line width=1pt,black!80,-stealth] (3.9,1.8)--(5.4,1.8);
    \draw[thick,black!80,dashed] (5.3,1.8)--(6.4,1.8);
    \node at (5.97,-4.20) {\textbf{(c)}\enspace C};
\end{scope}
\begin{scope}[thick,xshift=6.776cm,yshift=0cm,scale=0.55]
    \draw[thick] (3,1.8) circle(0.8cm);
    \node at (3,1.8) {HP};
    \draw[line width=1pt,red!75!black,-stealth] (3,2.7)--(3,3.4);
    \draw[line width=1pt,blue,-stealth] (3,-3.4)--(3,0.85);
    \draw(3.18,3.05) node[right,red!75!black] {$M$};
    \draw(3.07,-1.6) node[right,blue] {$M-P$};
    \draw(0.96,2.3) node[right,black!80] {$P$};
    \draw[line width=1pt,black!80,-stealth] (0.6,1.8)--(2.1,1.8);
\end{scope}
\end{tikzpicture}}
\caption{Heat and work currents for the three reservoir connections.
The engine (HE) and heat pump (HP) share (a) $T_c$,
(b) $T_m$, or (c) $T_h$.
The gross engine intake is $J$ and the pump output is $M$.
The dashed link represents the work buffer, and the two arrows
marked $P$ carry the same mean power. The useful heat enters
the reservoir at $T_m$.}
\label{fig:configs}
\end{figure*}

The way the cycles are timed also matters. In LD combined cycles
\cite{Guo2019,Guo2020,Li2021}, one engine cycle supplies the work
of one pump cycle and the four contact times add.
Li et al.~\cite{Li2021} compared all three connections under this constraint
and identified advantages of delivering both heat currents to
the space. Here each machine repeats its own cycle. The periods
and work per cycle may differ, while the mean work rates match
as in the irreversible Jaynes engine \cite{Muschik2008}. We
keep the parameters of each machine fixed and compare the net
heat needed to supply the same absolute load.

When both machines heat the space, the same device can serve as
an absorption refrigerator \cite{Ye2021}. Its optimal cooling
curve determines the optimal heating curve up to the load at
which cooling power is maximal. The heating load can increase
further even as cooling power falls. At fixed power a more
efficient engine draws less heat but also rejects less heat.
Which engine setting minimizes the source input at each of
these larger loads? Does directing both heat currents to the
space minimize that input at every common load? These
questions concern a change of engine branch as the load increases.
A second change occurs when we vary the intermediate temperature
at maximum load. We show that the engine efficiency at maximum
power between the hot and cold reservoirs determines the
temperature at which the optimal work rate vanishes.

The rest of the paper is organized as follows.
Section~\ref{sec:configs} specifies the three reservoir connections
and the mean power balance. Section~\ref{sec:composition} shows
how the heating load selects the engine efficiency branch.
We derive the LD current boundaries in Sec.~\ref{sec:ld} and
compare the three configurations at a common load in
Sec.~\ref{sec:ranking}. Section~\ref{sec:limits} examines how the COP
approaches its value at maximum load and how that maximum
changes with temperature. Section~\ref{sec:results} tests the
predictions numerically. Section~\ref{sec:conclusions} discusses
direct heating and the limits of the model. Appendices~\ref{app:general}--\ref{app:average} provide the constrained optimization details (Appendix~\ref{app:general}), the LD-boundary derivation (Appendix~\ref{app:curvature}), the small-load and local expansions (Appendices~\ref{app:small} and~\ref{app:lemma}), and the time-sharing and reservoir-reassignment arguments (Appendix~\ref{app:average}).

\section{Heat currents and operating conditions}\label{sec:configs}
\subsection{Simultaneous operation}

Let $T_c<T_m<T_h$ be the absolute reservoir temperatures. The heat engine (HE)
and heat pump (HP) have periods $t_e$ and $t_p$. In one cycle the HE
absorbs heat $Q_{\rm in}$ and produces work $W_e$. The HP consumes
work $W_p$ and delivers heat $Q_{\rm out}$. All four quantities are
positive magnitudes during active operation. A lossless work buffer
accommodates fluctuations within the cycles. With no secular change in
its stored energy, the mean work rates satisfy
\begin{equation}
 P=\frac{W_e}{t_e}=\frac{W_p}{t_p}.
 \label{eq:balance}
\end{equation}
At each operating point we repeat a fixed pair of cycles.
Unless stated otherwise, all heat passes through the two
machines. We assume that any pair of admissible operating
points satisfying Eq.~\eqref{eq:balance} can be combined. The
instantaneous work rates may differ. Long-time averages suffice when
the ratio of periods is irrational. We neglect direct thermal coupling
between the machines, heat leaks, and any cost of storing work.
Specific power couplings arise in thermoelectric
\cite{Meng2010}, Brownian \cite{ChenBrownian2024}, and
photothermal \cite{Badescu2025} heating models.

\begin{table}[t]
\caption{Reservoir pairs (hotter, colder), heating load, and net source
draw. Each entry in the last two columns is a heat current.}
\label{tab:currents}
\centering
\begin{tabular*}{\columnwidth}{@{\extracolsep{\fill}}ccccc@{}}
\toprule
$X$ & HE & HP & $\M$ & $D$\\
\midrule
A & $(T_h,T_c)$ & $(T_m,T_c)$ & $M$ & $J$\\
B & $(T_h,T_m)$ & $(T_m,T_c)$ & $J-P+M$ & $J$\\
C & $(T_h,T_m)$ & $(T_h,T_c)$ & $J-P$ & $J-M$\\
\bottomrule
\end{tabular*}
\end{table}

Denote the gross HE intake by $J=Q_{\rm in}/t_e$ and the HP heating
rate by $M=Q_{\rm out}/t_p$. The HE rejects $J-P$, and the HP draws
$M-P$ from its colder reservoir. We restrict the HP to $M\ge P$,
including the limiting case of pure work dissipation. For $P>0$ the
HE efficiency and HP COP are
\begin{equation}
 \eta=P/J,\qquad
 \ep=M/P .
 \label{eq:effs}
\end{equation}
Let $D$ be the net heat current drawn from $T_h$, and let $\M$ be
the heating load delivered to $T_m$. For configuration $X\in\{\mathrm A,\mathrm B,\mathrm C\}$ the
composite COP is $\psi_X=\M/D$. Zero-work limits are defined through
the currents. The ratios in Eq.~\eqref{eq:effs} are then used only
as limits.

\subsection{Reservoir connections}

Figure~\ref{fig:configs} and Table~\ref{tab:currents} specify the
three connections. In A the machines share $T_c$. The HE rejects heat to
the environment, and only the HP heats the space. In B they
share $T_m$ and both heat the space. In C they share $T_h$.
The HE alone heats the space, while the HP returns heat to
the source. Thus
$D=J-M$ in C, and the gross draw $J$ would overstate the cost.
Substituting Eq.~\eqref{eq:effs} gives
\begin{equation}
 \psi_{\mathrm{A}}=\eta\ep,\quad
 \psi_{\mathrm{B}}=1+\eta(\ep-1),\quad
 \psi_{\mathrm{C}}=\frac{1-\eta}{1-\eta\ep}.
 \label{eq:psiABC}
\end{equation}
These algebraic relations also occur for the corresponding combined
cycles \cite{Li2021}. In C the two Carnot bounds imply
$\eta\ep\le (T_h-T_m)/(T_h-T_c)<1$, so $D>0$. Both B and C have
$\psi_X\ge1$. In A the HE may reject more heat to the environment than
the HP extracts, giving $\psi_{\mathrm{A}}<1$. In that case direct transfer of
source heat to the space would require less source heat at the same load.

The choice of useful output matters. Heat transformers deliver heat
at $T_h$ \cite{ChenTransformer1997,Cao2023}, refrigerators extract
it at $T_c$, and hybrid machines can serve several purposes
\cite{Manzano2020}. Even at a given useful reservoir, changing the
cycle structure can change the bounds \cite{Li2022}. Our prescribed
load also differs from objectives combining COP and cooling power
\cite{Wang2012COP} or penalizing irreversibility \cite{Ahmadi2015}.

\subsection{Entropy production and reversible COP}

The signed heat current from the cold reservoir is $J_c=\M-D$.
The total entropy production rate of the two cyclic machines and their
reservoirs is
\begin{equation}
\begin{split}
 \dot S_{\rm tot}
 &=-\frac{D}{T_h}-\frac{J_c}{T_c}+\frac{\M}{T_m}\\
 &=D\left(\frac1{T_c}-\frac1{T_h}\right)
 -\M\left(\frac1{T_c}-\frac1{T_m}\right)\ge0 .
\end{split}
\label{eq:entropy}
\end{equation}
Writing $\ep_m=T_m/(T_m-T_c)$ and $\ep_h=T_h/(T_h-T_c)$ for the
two HP Carnot COPs, we obtain
\begin{equation}
 \psi_{\rev}=\frac{T_m(T_h-T_c)}{T_h(T_m-T_c)},\quad
 \psi_X=\frac{\psi_{\rev}}{1+T_c\ep_m\dot S_{\rm tot}/\M}.
 \label{eq:copEntropy}
\end{equation}
Equation~\eqref{eq:entropy} has the bilinear flux--force
form of irreversible thermodynamics
\cite{Onsager1931,Izumida2015}. With three reservoirs and
no external work, energy conservation leaves at most two
independent heat currents \cite{Correa2014,Mohanta2022}.
The conjugate forces are inverse temperature differences
$X_{ij}=1/T_i-1/T_j$, $i,j\in\{c,m,h\}$. For example,
eliminating $J_c$ gives $D X_{ch}+\M X_{mc}$, whereas
eliminating $\M$ gives $D X_{mh}+J_c X_{mc}$.
Neither identity requires linear response.

Eliminating the current at the shared reservoir in each
row of Table~\ref{tab:currents} gives
\begin{equation}
 \dot S_{\rm tot}=
 \begin{cases}
 J X_{ch}+M X_{mc},&\mathrm{A},\\
 J X_{mh}+(M-P)X_{mc},&\mathrm{B},\\
 (J-P)X_{mh}+(M-P)X_{hc},&\mathrm{C}.
 \end{cases}
 \label{eq:fluxforce}
\end{equation}
In C, for instance, $J-P=\M$ and $M-P=J_c$. The pump
Carnot COP is then $\ep_h$, but the factor in
Eq.~\eqref{eq:copEntropy} remains $\ep_m$.
At fixed positive load,
minimizing $D$ minimizes entropy production and maximizes the COP.
The reversible value follows from the common reservoir balance
\cite{Li2021}. To compare the three connections at finite rates, we must also
determine which heat currents are attainable in each of them.

\section{Optimization at prescribed heating load}\label{sec:composition}
\subsection{Constituent boundaries}\label{sec:region}

For a common power scale $S>0$, introduce the dimensionless rates
\begin{equation}
 (p,q,m,y,d)=(P,J,M,\M,D)/S .
 \label{eq:scale}
\end{equation}
Section~\ref{sec:ld} fixes $S$ for LD cycles. For each connection
$X$ we seek the least draw $d_{X,\min}(y)$ at a specified
$y>0$. Its domain gives the accessible loads up to $y_X^*$,
and the optimal COP is $\psi_{X,\max}(y)=y/d_{X,\min}(y)$.
A star denotes maximum power or load, or a quantity evaluated
at that maximum.
We suppress the configuration index on functions of a single machine,
using the reservoir pair of Table~\ref{tab:currents} in each case.

Power and efficiency compete in finite-rate engines
\cite{Curzon1975}, including Markovian engines
\cite{Shiraishi2016} and steady converters \cite{Benenti2017}.
Besides the highest efficiency at prescribed power
\cite{Ryabov2016,Holubec2016}, we need the lowest one to
determine the largest attainable heat rejection. Both boundaries
are related to the maximum power at prescribed efficiency
\cite{Ma2018,Zhao2022,Zhai2026}. They can also be identified
geometrically for a single engine \cite{ZhaiGeometry2026}.
Here the prescribed heating load determines which boundary
is needed.

Suppose the HE has a finite maximum power $\pstar$ and that the
attainable gross draws at fixed $0<p\le\pstar$ fill the interval
\begin{equation}
 q_-(p)=\frac{p}{\emax(p)}\le q\le
 q_+(p)=\frac{p}{\emin(p)} .
 \label{eq:interval}
\end{equation}
Here $\emax$ and $\emin$ are the largest and smallest HE efficiencies
at fixed power. Since $\eta=p/q$, the larger draw gives the
smaller efficiency. We assume continuous boundaries meeting at
$q_-(\pstar)=q_+(\pstar)=q^*$, with $\eta^*=\pstar/q^*$.
We take $q_-<q_+$ for $0<p<\pstar$.
We impose the Carnot bounds for both machines and
take $\emax$ to be nonincreasing, $q_-(0)=0$, and
$q_+(0)=q_0$ finite. Values at zero are limits in the closure of the
operating set.

For the HP we likewise assume that its upper boundary is
attainable. Optimization at fixed heating rate has been studied
for both endoreversible and LD pumps \cite{Sun1997,Ye2022}.
For an HP with maximum COP $\hpmax(m)$ at fixed output, define
{\thickmuskip=3mu\medmuskip=2mu
\begin{equation}
 w(m)=\frac{m}{\hpmax(m)},\enspace
 f(p)=w^{-1}(p),\enspace
 R(p)=f(p)-p .
 \label{eq:cap}
\end{equation}
}
Here $w(m)$ is the least input required to deliver $m$. We assume that
$\hpmax\ge1$ is nonincreasing, $w$ is continuous with $w(0)=0$, and
its range covers $[0,\pstar]$. Thus $w$ increases strictly, and $f$
is the largest HP output at input $p$. The largest heat current
extracted by the HP from its colder reservoir is $R(p)$.
We assume in addition that $R$ increases strictly with $p$.
This property allows us to compare the source draws at
different work rates. Wherever the derivatives exist,
\begin{equation}
 \kappa(m)=-\frac{\dd\ln\hpmax}{\dd\ln m},\qquad
 f'(p)=\frac{\hpmax(f(p))}{1+\kappa(f(p))}.
 \label{eq:slope}
\end{equation}
A decreasing $\hpmax$ by itself does not imply $f'>1$.
We use a configuration subscript on $f$ or $R$ whenever the
reservoir pair would otherwise be ambiguous.
Section~\ref{sec:ld} establishes this inequality for LD pumps.
Appendix~\ref{app:general} gives the constrained problem without it.

\subsection{Only the pump supplies heat (A)}\label{sec:A}

Here $m=y$. Any admissible HP needs $p\ge w(y)$, and $q_-(p)$
increases with $p$. Choosing the HP at its maximum COP and the HE
at its maximum efficiency therefore minimizes the net draw. Hence
\begin{gather}
 \psi_{\mathrm{A},\max}(y)=\emax\bigl(w(y)\bigr)\,\hpmax(y),
 \label{eq:MA}
\\
 y_{\mathrm{A}}^*=f(\pstar),\qquad
 \psi_{\mathrm{A}}^*=\eta^*\hpmax(y_{\mathrm{A}}^*).
 \label{eq:MAs}
\end{gather}
Thus the largest heating load in A requires maximum engine
power. The product in Eq.~\eqref{eq:MA}
has the same structure as the result for a simultaneous
absorption refrigerator \cite{Ye2021}. Replacing the HP by a reversible one gives the
upper bounds
\begin{equation}
 \psi_{\mathrm{A},\max}(y)\le\ep_m\emax(y/\ep_m),\qquad
 y_{\mathrm{A}}^*\le\ep_m\pstar .
 \label{eq:ult}
\end{equation}
Indeed, increasing the COP at fixed $y$ raises the second factor in
Eq.~\eqref{eq:MA} and lowers the required HE power. These inequalities
compare devices at a common absolute load for the same HE, without
rescaling the load by the capacity of each device.

\subsection{The engine supplies useful heat (B and C)}\label{sec:BC}

In B and C the first law gives $d=y+p-m\ge y-R(p)$. At a given
$p$ let $L_X$ and $U_X$ denote the loads obtained with the HP at
capacity and the HE at its smaller and larger draws, respectively.
Using the appropriate HP in each row gives
\begin{gather}
 L_{\mathrm{B}}(p)=q_-(p)+R(p),\quad
 U_{\mathrm{B}}(p)=q_+(p)+R(p),
 \label{eq:B}
\\
 L_{\mathrm{C}}(p)=q_-(p)-p,\qquad
 U_{\mathrm{C}}(p)=q_+(p)-p .
 \label{eq:C}
\end{gather}
In C the HP affects only the net draw. Each $L_X$ increases strictly
from zero, since $q_-(p)-p=p[1/\emax(p)-1]$ increases and $R$
increases. For $X=\mathrm B,\mathrm C$, the switch load and maximum load are
\begin{equation}
 y_\times^X=L_X(\pstar)=U_X(\pstar),\quad
 y_X^*=\max_{0\le p\le\pstar} U_X(p) .
 \label{eq:switch}
\end{equation}
We optimize over the closure of the attainable currents.
If the limiting load requires zero power, it is a supremum
when both machines must remain active. Endpoint COPs then
denote one-sided limits.
A distinct larger-draw branch is used only if $y_X^*>y_\times^X$.
The HE operates between the same reservoirs in B and C. The
switch loads therefore differ by $f_{\mathrm{B}}(\pstar)$, the heat
supplied by the pump in B at maximum HE power.

For $0<y\le y_\times^X$, let $p_y$ be the unique solution of
$L_X(p_y)=y$. It is feasible with both machines on their
maximum-efficiency boundaries. Any smaller $p$ gives
$d\ge y-R(p)>y-R(p_y)$. At larger $p$ in B, $d=q\ge q_-(p)>q_-(p_y)$.
In C a larger $p$ would already deliver more than $y$ at the smallest
HE draw. This proves optimality on the first branch.

\begin{figure*}[t]
\centering
\includegraphics[width=.96\textwidth]{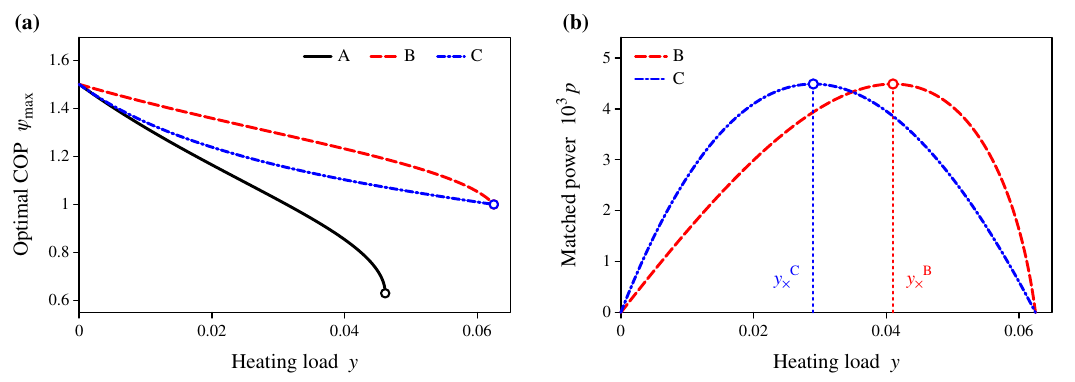}
\caption{Performance of the three connections for
$T_c/T_h=1/2$ and $T_m/T_h=3/4$, with equal entropy current
scales and unit dissipation ratios (Sec.~\ref{sec:ld}).
(a) Maximum COP at prescribed heating load. Open circles
mark the maximum loads. B and C have a common endpoint
at unit COP for these parameters.
(b) Matched power at maximum COP in B and C. The circles mark
maximum engine power and the vertical lines give the corresponding
loads. Both systems can supply more heat at lower power.}
\label{fig:pf}
\end{figure*}

For $y_\times^X<y\le y_X^*$, take $p_y$ to be the largest
root of $U_X(p_y)=y$. Such a root exists by continuity since
$U_X(\pstar)<y$. Beyond it even the largest attainable load falls
short. A smaller $p$ again incurs a larger cost because $R$ increases.
At this root the HE must take its largest draw. In B the load
forces the HP to operate at capacity. In C this choice minimizes
the net draw. In both regimes the result is
\begin{equation}
 \psi_{X,\max}(y)=\frac{y}{y-R(p_y)},\qquad X=\mathrm B,\mathrm C .
 \label{eq:optBC}
\end{equation}
Equations~\eqref{eq:MA} and \eqref{eq:optBC} give the optimal
COP over the full range of loads. Figure~\ref{fig:pf} illustrates
the three curves for LD cycles. In B and C the optimal work rate
increases up to the switch and decreases if the load can be
raised further. Above the switch the HE supplies more heat to the space as its work
rate falls. Its efficiency then equals $\emin(p_y)$ for $p_y>0$.

In B the same pair of machines can be operated as an absorption
refrigerator \cite{Ye2021}. At a given operating point its cooling
power in units of $S$ is $m-p$, and its COP is
$(m-p)/q=\psi_{\mathrm B}-1$. Specifying $m-p$ and specifying
$y=q+m-p$ impose different constraints. Since $R(p)$ increases,
the maximum cooling power is $R_{\mathrm B}(\pstar)$. The
corresponding heating load is $y_\times^{\mathrm B}$. For LD
cycles the heating load can increase further even as the cold
uptake decreases (Sec.~\ref{sec:turn}).

\subsection{Engine efficiency at fixed power and at fixed load}

Choose B or C and consider a load with $p_y>0$.
Let $\mathcal A_X(y)$ contain the pairs of operating points that
supply this load without a direct heating path.
In B the source draw is $q$ and its minimum is
$q_y=y-R_{\mathrm{B}}(p_y)$. Above the switch this equals $q_+(p_y)$.
Every feasible pair with $p\le p_y$ has
$q\ge q_y$, hence $\eta=p/q\le p_y/q_y$. Above the switch
there is no feasible $p>p_y$. Below the switch, a feasible
$p>p_y$ gives $\eta\le\emax(p)\le\emax(p_y)$.
In C the engine intake is $q=y+p$, so $\eta=p/(y+p)$ increases
with power. In this connection $p_y$ is the greatest feasible
power on both sides of the switch. Thus for $X=\mathrm B,\mathrm C$,
\begin{equation}
 \max_{\mathcal A_X(y)}\eta =
 \begin{cases}
  \emax(p_y), & y\le y_\times^X,\\
  \emin(p_y), & y>y_\times^X.
 \end{cases}
 \label{eq:loadeta}
\end{equation}
If the power and pump setting are held fixed and the load is allowed to vary, Eq.~\eqref{eq:psiABC} gives
\begin{equation}
 \left.\frac{\partial\psi_X}{\partial\eta}\right|_{p,\ep}
 =\begin{cases}
 \ep-1,& X=\mathrm B,\\
 (\ep-1)/(1-\eta\ep)^2,& X=\mathrm C.
 \end{cases}
 \label{eq:copderivative}
\end{equation}
Both derivatives are positive for $\ep>1$. Raising $\eta$ at
fixed $p_y$ reduces engine rejection. Above the switch, the
pump in B is already at capacity, and in C it delivers no heat
to the space. The higher COP would therefore come at a lower
load. Figure~\ref{fig:switch} illustrates the difference
for B.

\subsection{Reversible-pump bound for B and C}

Enlarge the HP output interval at each input to $[p,\ep_0p]$, with $\ep_0$ the
Carnot COP for the relevant pair. This relaxation contains every
original operating point. The preceding proof selects its upper
endpoint because $(\ep_0-1)p$ increases strictly. Thus using
$f(p)=\ep_0p$ in Eqs.~\eqref{eq:B}--\eqref{eq:optBC} bounds the
COP from above at fixed $y$. The maximum load in C is unchanged,
as its load is independent of the HP output at fixed HE currents.

\section{Low-dissipation cycles}\label{sec:ld}
\subsection{Contact times and power scales}

To evaluate Eqs.~\eqref{eq:MA} and \eqref{eq:optBC} we need the
two limiting engine intakes at each power and the maximum pump
output. We now derive all three from the LD model
\cite{Esposito2010}. For a given path of the working substance
one can vary the time spent on each isotherm \cite{Johal2019}. The dissipation coefficients can depend on
the path and the control protocol \cite{Schmiedl2008,Ma2018Protocol}.
Slow-driving theory relates this dependence to thermodynamic
geometry \cite{Sivak2012,Brandner2020}. Inverse-time entropy
production has also been measured in a finite-time compression
experiment \cite{Ma2020Experiment}. Here we keep the cycle paths
and the accessible controls fixed. Optimizing the paths themselves
or imposing amplitude constraints would change the underlying
problem \cite{Abiuso2020,Ye2022Control}.

For each machine $j=e,p$, let $T_{j,+}>T_{j,-}$ be the temperatures
of its hotter and colder contacts, and let $\tau_j=T_{j,-}/T_{j,+}$.
The corresponding contact durations are $t_{j,+}$ and $t_{j,-}$.
We neglect the durations and entropy production of the adiabats,
so $t_j=t_{j,+}+t_{j,-}$.
The magnitude of the working substance's entropy change on either
isotherm is $\Delta S_j>0$. The entropy generated at contact $\pm$
is $\sigma_{j,\pm}/t_{j,\pm}$, with positive, time-independent
coefficients of dimension entropy times time \cite{Esposito2010,Ye2022}.
Denote the absorbing and rejecting contacts by $\mathrm{in}$ and
$\mathrm{out}$, respectively. The heat magnitudes per cycle are
\begin{subequations}\label{eq:heats}
\begin{align}
 Q_{j,\rm in}&=T_{j,\rm in}(\Delta S_j-\sigma_{j,\rm in}/t_{j,\rm in}), \label{eq:heats-a}\\
 Q_{j,\rm out}&=T_{j,\rm out}(\Delta S_j+\sigma_{j,\rm out}/t_{j,\rm out}). \label{eq:heats-b}
\end{align}
\end{subequations}
The HE absorbs at $+$ and the HP at $-$. We require $Q_{j,\rm in}\ge0$.

Use the reduced times $u_{j,\pm}=t_{j,\pm}\Delta S_j/\sigma_{j,+}$
and define
\begin{subequations}\label{eq:units}
\begin{gather}
 s_j=\frac{\sigma_{j,-}}{\sigma_{j,+}},\qquad
 I_j=\frac{\Delta S_j^2}{\sigma_{j,+}}, \label{eq:units-a}\\
 S=T_h I_e,\qquad
 \alpha=\frac{I_p}{I_e},\qquad
 \beta=\frac{T_{p,+}}{T_h}\alpha . \label{eq:units-b}
\end{gather}
\end{subequations}
Here $I_j$ is an entropy current scale. The HP power scale is $\beta S$.
In particular $\beta=\alpha T_m/T_h$ in A and B, and $\beta=\alpha$
in C. The choice $s_j=1$ means equal coefficients of
entropy production on the two contacts of machine $j$.
If the LD constants are instead defined through irreversible heat
$T_{j,\pm}\sigma_{j,\pm}/t_{j,\pm}$, their cold-to-hot ratio is
$\tau_j s_j$. This distinction matters when comparing LD conventions or
mapping a heat-transfer law to an entropy-production model
\cite{Gonzalez2017}.

\subsection{Boundary of the entropy currents}\label{sec:boundary}

For a single machine divide each heat rate by its contact temperature
and by $I_j$. Denote the resulting absorbed and rejected entropy
currents by $z$ and $x$, respectively. Write
$n=1/(u_{j,+}+u_{j,-})$ and let $v$ be the fraction of the cycle
spent absorbing heat. With $a$ and $b$ the respective coefficients
in units of $\sigma_{j,+}$, Eqs.~\eqref{eq:heats-a} and \eqref{eq:heats-b} become
\begin{equation}
 z=n-\frac{a n^2}{v},\qquad
 x=n+\frac{b n^2}{1-v}.
 \label{eq:currents}
\end{equation}
This auxiliary set imposes $z\ge0$. For the HE we separately
require $p\ge0$ in Eq.~\eqref{eq:engine}.
The pairs $(a,b)$ are $(1,s_e)$ for the HE and $(s_p,1)$ for the HP.
Let $\mathcal G_{a,b}(x)$ be the maximum $z$ at fixed $x$. This one
function gives the boundaries for both machines. Unified performance
criteria have been studied for forward and reversed cycles
\cite{deTomas2012,deTomas2013}, as have general power--efficiency
relations \cite{MaFu2025}. An advantage of using entropy currents here is that the same
boundary applies when a reservoir is reassigned at fixed LD
parameters.

To find it, choose $0<\lambda<1$. Maximizing $z-\lambda x$ first
over $0<v<1$ and then over $n>0$ gives
\begin{equation}
\begin{split}
 z-\lambda x
 &=(1-\lambda)n-\left(\frac a v+\frac{\lambda b}{1-v}\right)n^2\\
 &\le H_{a,b}(\lambda)
 =\frac{(1-\lambda)^2}{4(\sqrt a+\sqrt{\lambda b})^2}.
\end{split}
\label{eq:support}
\end{equation}
The first step follows from
$a/v+\lambda b/(1-v)\ge(\sqrt a+\sqrt{\lambda b})^2$.
Equality in Eq.~\eqref{eq:support} holds for
\begin{equation}
 v=\frac{\sqrt a}{\sqrt a+\sqrt{\lambda b}},\qquad
 n=\frac{1-\lambda}{2(\sqrt a+\sqrt{\lambda b})^2}.
 \label{eq:contacts}
\end{equation}
The contact allocation depends on what is held fixed. For
$a=b=1$, Eq.~\eqref{eq:contacts} gives $v=1/2+n$. By contrast,
maximizing the efficiency of either machine at fixed cycle
duration amounts to maximizing $z/x$ at fixed $n$.
Inserting Eq.~\eqref{eq:currents} into $\partial_v(z/x)=0$ gives
$v=(1+n)/2$, as in the symmetric cases of
Eqs.~(11) and (13) of Ref.~\cite{Guo2020} and
Eqs.~(26)--(31) of Ref.~\cite{Li2021}. In these references
the coefficients in the fractional heat corrections correspond
to $\sigma_{j,\pm}/\Delta S_j$ in our notation.
Thus rescaling the total cycle time alone would not give the
optimal currents at a prescribed load.

At the contacts that maximize $z-\lambda x$ [Eq.~\eqref{eq:contacts}], the line
$z=H_{a,b}+\lambda x$ touches the
attainable set. Differentiating the maximum with respect to $\lambda$
gives, with $H=H_{a,b}$,
\begin{subequations}\label{eq:param}
\begin{align}
 x&=-H'(\lambda),& \mathcal G_{a,b}(x)&=H(\lambda)+\lambda x, \label{eq:param-a}\\
 \mathcal G_{a,b}'(x)&=\lambda,& \mathcal G_{a,b}''(x)&=-1/H''(\lambda)<0 . \label{eq:param-b}
\end{align}
\end{subequations}
Appendix~\ref{app:curvature} verifies that this parametrization covers
every $x>0$ and that all $0\le z\le\mathcal G_{a,b}(x)$ are feasible.
Thus the boundary is increasing, strictly concave, and bounded, with
$\mathcal G_{a,b}(0)=0$ and $\mathcal G_{a,b}'(0)=1$.
In the rest of the paper write
\begin{equation}
 g(x)=\mathcal G_{1,s_e}(x),\qquad
 h(x)=\mathcal G_{s_p,1}(x).
 \label{eq:gh}
\end{equation}

\subsection{Engine branches}\label{sec:engine}

Let $k$ denote the HE's reduced rejected entropy current.
Its absorbed entropy current is $q$, since $T_{e,+}=T_h$.
The first law and the engine boundary in Eq.~\eqref{eq:gh} imply
\begin{equation}
 p=q-\tau_e k,\qquad
 p\le F(k)\equiv g(k)-\tau_e k .
 \label{eq:engine}
\end{equation}
The function $F$ is strictly concave, starts at zero with positive
slope, and tends to $-\infty$. Its unique maximum occurs at
$g'(k^*)=\tau_e$, hence
\begin{equation}
 \pstar=H_{1,s_e}(\tau_e) =\frac{(1-\tau_e)^2}{4(1+\sqrt{s_e\tau_e})^2},\qquad
 q^*=g(k^*).
 \label{eq:pstar}
\end{equation}
For $0<p<\pstar$, let $k_-(p)<k^*<k_+(p)$ be the two roots of
$F(k)=p$. Every intermediate $k$ is attainable at $q=p+\tau_e k$.
Consequently,
\begin{equation}
 q_\pm(p)=g(k_\pm(p))=p+\tau_e k_\pm(p).
 \label{eq:qpm}
\end{equation}
Differentiation yields
$q_\pm'=g'(k_\pm)/[g'(k_\pm)-\tau_e]$. Thus $q_-'(p)>1$ and
$q_+'(p)<0$.
Moreover $p/q_-=1-\tau_e k_-/g(k_-)$ decreases with $p$ by
strict concavity of $g$. On the larger-draw branch,
\begin{equation}
 q_+''(p)=\frac{-\tau_e g''(k_+)}
 {[g'(k_+)-\tau_e]^3}<0 .
 \label{eq:qcurv}
\end{equation}
Let $k_0>k^*$ denote the positive root of $F(k_0)=0$. At this
endpoint the HE transfers heat without producing net work. Defining
$\ell=-q_+'(0)$, we have
{\thickmuskip=3mu\medmuskip=2mu
\begin{equation}
 q_0=\tau_e k_0,\enspace
 \ell=\frac{g'(k_0)}{\tau_e-g'(k_0)},\enspace
 q_+(p)=q_0-\ell p+\ord(p^2).
 \label{eq:qzero}
\end{equation}
}
This is a property of the cyclic LD model. It does not describe a
separate parasitic heat leak.

\subsection{Pump capacity}\label{sec:pump}

At HP output $m$ the reduced rejected entropy current in its own
units is $m/\beta$. Maximizing the cold uptake minimizes the work
input, giving
\begin{equation}
 w(m)=m-\beta\tau_p h(m/\beta),\quad
 \hpmax(m)=m/w(m).
 \label{eq:pump}
\end{equation}
The HP can draw any cold current from zero to its maximum
(Appendix~\ref{app:curvature}). At fixed $p$, this gives precisely
$p\le m\le f(p)$, since $w(m)\le p\le m$.
Since $h$ is strictly concave, $w$ is strictly convex. Thus
$w(0)=0$ implies that $\hpmax$ decreases with $m$.
For finite $m=f(p)$,
\begin{subequations}\label{eq:fcurv}
\begin{align}
 f'(p)&=\frac{1}{1-\tau_p h'(m/\beta)}>1, \label{eq:fcurv-a}\\
 f''(p)&=\frac{\tau_p h''(m/\beta)}
 {\beta[1-\tau_p h'(m/\beta)]^3}<0 . \label{eq:fcurv-b}
\end{align}
\end{subequations}
The slope decreases from the HP Carnot COP at zero input towards
unity at large input. In particular, $R$ is strictly increasing and
strictly concave for any positive $s_p$. The unbounded heating rate
of this idealized standalone pump \cite{Ye2022} comes from its
unbounded work input. Its cold uptake remains bounded. In the opposite limit,
$g'(0)=h'(0)=1$ implies $\emax(0)=1-\tau_e$ and
$\hpmax(0)=\ep_0\equiv 1/(1-\tau_p)$ by continuity. The optimal COPs of A, B, and C thus approach $\psi_{\rev}$
as $y\downarrow0$.

\subsection{Closed forms at unit dissipation ratios}\label{sec:closed}

For $a=b=1$, Eq.~\eqref{eq:param-a} gives
$\mathcal G_{1,1}(x)=x/(1+4x)$. For $s_e=1$ set $\eta_0=1-\tau_e$.
Equation~\eqref{eq:qpm} gives the two HE efficiencies
\begin{equation}
 \eta_{\pm}(p)
 =\frac{\eta_0+4p\pm\sqrt{(\eta_0+4p)^2-16p}}{2},
 \label{eq:etaopt1}
\end{equation}
where $\eta_+=\emax$ corresponds to $q_-$, and
$\eta_-=\emin$ to $q_+$. Here $q_0=\eta_0/4$ and
$\ell=\tau_e/\eta_0$. For $s_p=1$,
Eq.~\eqref{eq:pump} yields
\begin{subequations}\label{eq:hp1}
{\thickmuskip=3mu\medmuskip=2mu
\begin{gather}
 \hpmax(m)=\frac{\ep_0(1+4m/\beta)}{1+4\ep_0 m/\beta}, \label{eq:hp1-a}\\
 f(p)=\frac{\beta}{8} \left(\sqrt{\xi^2+16p/\beta}-\xi\right),\enspace
 \xi=1-\tau_p-4p/\beta . \label{eq:hp1-b}
\end{gather}
}
\end{subequations}
The temperature ratios refer to the contacts of the machine
being evaluated. For B with $s_e=s_p=1$, the two constituent
boundaries in dimensional units read
\begin{equation}
 \eta=1-\frac{T_m}{T_h-4J/I_e},\qquad
 \ep=\frac{T_m+4M/I_p}{T_m-T_c+4M/I_p}.
 \label{eq:dimensional}
\end{equation}
These expressions reproduce Eqs.~(11) and (13) of Chen and
Andresen \cite{ChenAndresen1995} upon identifying their effective
conductances $U_h A_h=I_e/4$ and $U_p A_p=I_p/4$, with $A_h,A_p$
the areas assigned to the engine and pump. The correspondence
for a single LD pump is discussed in Ref.~\cite{Ye2022}.
In Eq.~(16) of Ref.~\cite{ChenAndresen1995} the area split is
then optimized at each load under a total area constraint.
Here the two current scales stay fixed as the load varies.

\begin{figure*}[t]
\centering
\includegraphics[width=.988\textwidth]{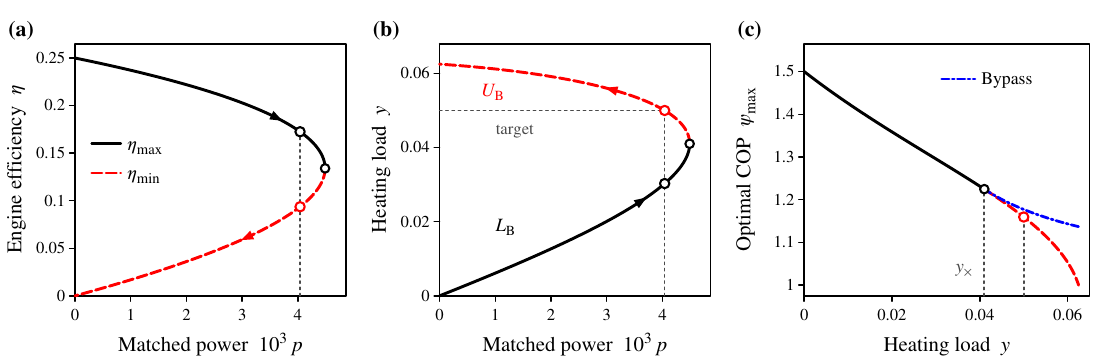}
\caption{Two limiting engine settings at the same power in B
for the parameters of Fig.~\ref{fig:pf}. The solid black and
dashed red curves correspond to the highest and lowest
engine efficiencies at each power, respectively.
(a) Engine efficiency. (b) Heating load with the pump at
capacity. Arrows follow increasing optimal load. Vertical
guides mark the power selected for $y=0.05$. Only the
setting on the dashed curve supplies this load at that power.
(c) Maximum COP at each load. The blue dash-dotted curve allows a
direct heating path of sufficient capacity
(Sec.~\ref{sec:bypass}). The branches meet at the switch
$y_\times=y_\times^{\mathrm B}$.}
\label{fig:switch}
\end{figure*}

\subsection{Smooth passage through the switch}\label{sec:turn}

Write $t=T_m/T_h$ and $c=T_c/T_h$. For B and C, $\tau_e=t$.
On the HE boundary $q=g(k)$ and $p=F(k)=g(k)-tk$, so the
engine supplies $q-p=tk$ to the heated space. With the HP at
capacity, Table~\ref{tab:currents} gives
\begin{equation}
 y_{\mathrm{B}}(k)=tk+f_{\mathrm{B}}(F(k)),\qquad
 y_{\mathrm{C}}(k)=tk .
 \label{eq:localpath}
\end{equation}
The smaller-draw branch has $k<k^*$ and the larger-draw branch
has $k>k^*$. Both loads increase up to $k^*$ and have derivative
$t>0$ there because $F'(k^*)=0$. Beyond $k^*$ the power decreases.
Since $y_{\mathrm{B}}''=f_{\mathrm{B}}''(F)(F')^2+f_{\mathrm{B}}'(F)g''<0$, the first crossing
of a prescribed load above the switch gives the largest feasible
power, even if there is a second crossing. In C the crossing is
unique.

Thus $k$ is a smooth function of $y$ through the switch. Where
$y_X'(k)\ne0$, the optimal curve satisfies $\dd p_y/\dd y=F'/y_X'$.
At $k^*$ this
derivative vanishes and the second derivative is $F''(k^*)/t^2$.
For $\Delta y=y-y_\times^X$ we obtain
\begin{equation}
 p_y=\pstar+\frac{g''(k^*)}{2t^2}(\Delta y)^2
       +\ord(|\Delta y|^3).
 \label{eq:turn}
\end{equation}
In C this also follows directly from $p_y=g(y/t)-y$.
The pump affects the switch load in B but drops out of the
quadratic coefficient. By Eq.~\eqref{eq:optBC} the COP slope
at the switch is $-R_X(\pstar)/[y_\times^X-R_X(\pstar)]^2$.
The square-root behavior in Sec.~\ref{sec:limits} arises at
a maximum of the load, away from this regular switch.

\subsection{Relation to optimal cooling in B}\label{sec:cool}

The two branches in B can also be understood by fixing the
cooling power $r_c=m-p>0$. Write $\chi=r_c/q$ for the
refrigerator COP. Given $r_c\le R_{\mathrm B}(\pstar)$, the
pump needs at least $p_r=R_{\mathrm B}^{-1}(r_c)$. Since
$q_-$ increases and $q_+$ decreases with $p$ for LD cycles,
the largest interval of engine draws occurs at $p_r$.
Every draw in this interval is feasible at $p_r$ by
Sec.~\ref{sec:engine}. Thus
\begin{equation}
 \chi_{\max}(r_c)=\frac{r_c}{q_-(p_r)},\qquad
 \chi_{\min}(r_c)=\frac{r_c}{q_+(p_r)} .
 \label{eq:coolingbounds}
\end{equation}
The upper bound in Eq.~\eqref{eq:coolingbounds} gives the optimum of the simultaneous
absorption refrigerator [Eq.~(12) of Ref.~\cite{Ye2021}]. Using
$y=r_c(1+1/\chi)$ and $\psi_{\mathrm B}=1+\chi$ maps this
upper cooling boundary onto the heating optimum up to
$y_\times^{\mathrm B}$. For larger loads with $p_y>0$, the
optimal heating point instead lies on the lower cooling
boundary. If two points on that boundary deliver the same
load, the larger $r_c$ minimizes the draw $y-r_c$.
This part of the heating curve cannot be inferred from the
maximum cooling COP alone.

\section{Performance at a common heating load}\label{sec:ranking}

\subsection{Minimum source input and maximum COP}\label{sec:convex}

For each fixed connection, the least net heat current drawn
from the source is a strictly convex function of the heating
load. This statement holds at fixed reservoir temperatures and
finite positive LD parameters, with no direct heating path.
We work on the closure of the attainable currents and set
$d_{X,\min}(0)=0$.

To prove it, consider the HE and HP currents in
Eqs.~\eqref{eq:engine} and \eqref{eq:pump}. For $k,m\ge0$,
the feasible currents satisfy
\begin{equation}
 \tau_e k\le q\le g(k),\quad
 p=q-\tau_e k,\quad
 w(m)\le p\le m .
 \label{eq:feasible}
\end{equation}
These conditions are also sufficient. The set is convex
since $g$ is concave and $w$ is convex.
Within one connection both $y$ and $d$ are linear functions
of the currents. Convexity alone would allow a linear portion
of the minimum input curve. Two properties of the optimum
exclude it.

First, every positive-load optimum satisfies $q=g(k)$.
In A it must attain $q_-(w(y))$. In B and C the strict
comparisons in Sec.~\ref{sec:BC} fix $p_y$ and require
$q_-(p_y)$ or $q_+(p_y)$. Both draws lie on the boundary
by Eq.~\eqref{eq:qpm}. Second, the optimal $k$ increases
strictly with $y$. In A it equals $k_-(w(y))$, and in C
it equals $y/t$. In B it is the inverse of the increasing
part of $y_{\mathrm B}(k)$ in Eq.~\eqref{eq:localpath}, from
the origin to its first maximum. The conclusions extend to
the limiting loads by continuity.

Take optimal currents at two loads $0\le y_1<y_2\le y_X^*$
and use the origin if $y_1=0$. Denote their convex combination
with weights $1-\theta,\theta$ by a subscript $\theta$,
where $0<\theta<1$. The combined currents are feasible at
$y_\theta=(1-\theta)y_1+\theta y_2$. Since $k_1\ne k_2$,
strict concavity gives
\begin{equation}
 q_\theta=(1-\theta)g(k_1)+\theta g(k_2)<g(k_\theta).
 \label{eq:strictg}
\end{equation}
They cannot be optimal. Consequently,
\begin{equation}
 d_{X,\min}(y_\theta)<
 (1-\theta)d_{X,\min}(y_1)+\theta d_{X,\min}(y_2).
 \label{eq:strictd}
\end{equation}
With $y_1=0$ this shows that $d_{X,\min}(y)/y$ increases
strictly for $y>0$. Its reciprocal, the maximum COP,
decreases strictly throughout the load range
[Fig.~\ref{fig:pf}(a)], including across the switch.
The strict inequality relies on the boundary curvature in
Eq.~\eqref{eq:param-b}. The nonincreasing constituent
efficiencies assumed in Sec.~\ref{sec:region} alone would
not exclude constant efficiencies over a finite interval.

\subsection{Comparison of the three connections}

We compare the heat required from the hot reservoir to supply
the same load in each connection. We keep the three temperatures,
the entropy current scales $I_e,I_p$, and the dissipation ratios
$s_e,s_p$ fixed when reassigning the reservoirs. Equal $y$ then
means equal dimensional heating rates. Over the common range
of positive loads we show that B requires less heat from the
source than A and at most as much as C.

Set $L=y/t$.
In units of $I_e$, let $v_p$ and $z_p$ be the pump's rejected and
absorbed entropy currents. Then
\begin{equation}
 q\le g(k),\qquad
 z_p\le H_p(v_p)\equiv\alpha h(v_p/\alpha).
 \label{eq:maps}
\end{equation}
Both $g$ and $H_p$ vanish at zero and have derivatives strictly
between zero and one at positive arguments. In B the load condition
is $k+v_p=L$. Consider the continuous function
\begin{equation}
 \Phi_L(x)=g(x)+cH_p(L-x)-tL,\qquad 0\le x\le L .
 \label{eq:Phi}
\end{equation}
Since $c<t$, $\Phi_L(0)<0$. At any root $x$, operating both
machines on their entropy boundaries gives a feasible B point.
Indeed, the work balance reads
$g(x)-tx=t(L-x)-cH_p(L-x)\ge0$, and the net draw is
$d_{\mathrm{B}}=tL-cH_p(L-x)$. Thus any trial point $x_0$ with
$\Phi_L(x_0)\ge0$ guarantees a root $x\le x_0$.

First consider A. If $\psi_{\mathrm{A}}<1$, B is better wherever
feasible. Otherwise $v_p=L$ and the first law gives
$d_{\mathrm{A}}=q=tL-c(z_p-k)$ with $0<k\le z_p\le H_p(L)<L$.
Since $H_p(L)-H_p(L-k)<k$ for $k>0$,
\begin{equation}
 \label{eq:rankA}
 \Phi_L(k)\ge c[H_p(L-k)-z_p+k]>0 .
\end{equation}
A root $x<k$ therefore gives $d_{\mathrm{B}}=tL-cH_p(L-x)<d_{\mathrm{A}}$. In particular any load
attainable in A above the capacity of B requires $\psi_{\mathrm{A}}<1$.

For C we have $k=L$ and
$q=tL+v_p-cz_p\le g(L)$. Since $z_p\le v_p$ and $g(L)<L$,
$(1-c)v_p<(1-t)L$, hence $v_p<L$. At $x_0=L-v_p$,
\begin{equation}
 \label{eq:rankC}
 \Phi_L(L-v_p)\ge g(L)-v_p+cH_p(v_p)-tL\ge0 .
\end{equation}
The first inequality is strict for $v_p>0$ because $g'<1$.
At the root, $d_{\mathrm{B}}\le tL-cz_p=d_{\mathrm{C}}$.
The inequality is strict for a running HP.
Thus $y_{\mathrm{B}}^*\ge y_{\mathrm{C}}^*$. A tie of the optimal COPs at positive load
requires a stopped pump in C and can occur at the common zero-work
endpoint identified below.

A high COP at a common load and a large heating capacity are
distinct criteria. A and C have no fixed ordering
of their COPs, as shown in
Appendix~\ref{app:small}.

\section{Behavior near maximum load}\label{sec:limits}

The preceding comparison holds at a common absolute load.
We now reduce the heating rate of each configuration by a
small fraction of its own maximum and ask how much its
optimal COP increases. Define the fractional load loss
$\delta_X$ and the relative gain $G_X$ by
\begin{subequations}\label{eq:gain}
\begin{gather}
 \delta_X=1-y/y_X^*,\qquad
 \psi_X^*=\psi_{X,\max}(y_X^*), \label{eq:gain-a}\\
 G_X=\frac{\psi_{X,\max}(y)-\psi_X^*}{\psi_X^*}. \label{eq:gain-b}
\end{gather}
\end{subequations}
For $0<\delta_X\ll1$ the exponent of the gain depends on how
the maximum is reached. A quadratic load deficit with a nonzero
COP gradient gives a square-root gain \cite{Holubec2016}.
An endpoint can give a linear gain \cite{Holubec2020}.
Appendix~\ref{app:lemma} treats several controls. Here we use
the optimal curves to select the relevant side of each maximum.

\subsection{Engine-limited maximum in A}

Writing $p=F(k)$ on the HE boundary, expansion at $k^*$ gives
$\pstar-p=-g''(k^*)(k-k^*)^2/2+\ord(|k-k^*|^3)$.
On the smaller-draw branch $k<k^*$, where
$q=q^*+\tau_e(k-k^*)+\ord((k-k^*)^2)$. Thus
\begin{subequations}\label{eq:Ke}
\begin{align}
 \frac{\emax(p)}{\eta^*}-1
 &=K_e\sqrt{1-p/\pstar}+\ord(1-p/\pstar), \label{eq:Ke-a}\\
 K_e&=\frac{\tau_e}{q^*}
 \sqrt{\frac{2\pstar}{-g''(k^*)}} . \label{eq:Ke-b}
\end{align}
\end{subequations}
For $s_e=1$, $K_e=\tau_e^{1/4}$. By Eq.~\eqref{eq:slope},
$1-w(y)/\pstar=[1+\kappa(y_{\mathrm{A}}^*)]\delta_{\mathrm{A}}+\ord(\delta_{\mathrm{A}}^2)$.
The HP COP varies smoothly at $y_{\mathrm{A}}^*$, so Eq.~\eqref{eq:MA} yields
\begin{equation}
 G_{\mathrm{A}}=C_{\mathrm{A}}\sqrt{\delta_{\mathrm{A}}}+\ord(\delta_{\mathrm{A}}),\quad
 C_{\mathrm{A}}=K_e\sqrt{1+\kappa(y_{\mathrm{A}}^*)}.
 \label{eq:sqrt}
\end{equation}
The HE supplies the square-root dependence. The HP modifies the coefficient
because the required input changes with the heating load. Under the assumptions
of Sec.~\ref{sec:composition}, this factorization holds for any smooth
pump input function and HE boundary with the expansion in Eq.~\eqref{eq:Ke-a}.

\subsection{Location of the maximum in B and C}

For these configurations $\tau_e=t$. The upper load $U_{\mathrm{C}}=q_+-p$
is strictly decreasing, so $y_{\mathrm{C}}^*=q_0$ and $\psi_{\mathrm{C}}^*=1$.
For B, Eqs.~\eqref{eq:qcurv} and \eqref{eq:fcurv-b} show that
$U_{\mathrm{B}}=q_++R$ is strictly concave. Its derivative tends to $-\infty$
as $p\uparrow\pstar$ and satisfies
\begin{equation}
 U_{\mathrm{B}}'(0)=\ep_m-1-\ell
 =\frac{t}{t-c}-\frac{t}{t-g'(k_0)} .
 \label{eq:criterion}
\end{equation}
If $c\le g'(k_0)$, B has $y_{\mathrm{B}}^*=q_0$ at $p=0$, with $\psi_{\mathrm{B}}^*=1$.
If $c>g'(k_0)$, there is a unique interior maximizer $p_0>0$
with $U_{\mathrm{B}}'(p_0)=0$, $y_{\mathrm{B}}^*>q_0$, and $\psi_{\mathrm{B}}^*>1$.
At the zero-power endpoint in C, and in B when
$c\le g'(k_0)$, the HE can still transfer heat at finite
contact times. The HP cannot run at nonzero output since
$w(m)>0$ for $m>0$. Thus $q_0$ is reached only with the
pump stopped or in the closure of the operating set.

The two terms in $U_{\mathrm B}'(0)$ have a simple interpretation.
When the engine starts to produce work, the pump gains cold
uptake at the rate $\ep_m-1$ per unit power. The engine intake
on the larger-draw branch falls at the rate $\ell$. Their
difference determines whether the heating load initially rises
or falls.

The criterion gives an explicit transition temperature for
arbitrary positive dissipation ratios. Put $r=\sqrt{s_e}$,
$H=H_{1,s_e}$, and $\lambda_0=g'(k_0)$. At zero work,
$g(k_0)=tk_0$ and $k_0=-H'(\lambda_0)$, so
\begin{equation}
 t=\mathcal T(\lambda_0),\qquad
 \mathcal T(\lambda)=\lambda-\frac{H(\lambda)}{H'(\lambda)}.
 \label{eq:implicit}
\end{equation}
Differentiation gives $\mathcal T'=HH''/(H')^2>0$. Define
$t_{\rm cr}=\mathcal T(c)$. Then $\lambda_0-c$ has the sign
of $t-t_{\rm cr}$. Substitution of
$H=(1-\lambda)^2/[4(1+r\sqrt\lambda)^2]$ gives
\begin{equation}
 t_{\rm cr}=\mathcal T(c)
 =\frac{\sqrt c\,(1+c+2r\sqrt c)}{2\sqrt c+r(1+c)} .
 \label{eq:tcrit}
\end{equation}
One can check the direction of the transition directly from
Eq.~\eqref{eq:localpath}. At $k_0$ the left derivative is
$y_{\mathrm{B}}'(k_0)=t+f_{\mathrm{B}}'(0)(\lambda_0-t)=t(\lambda_0-c)/(t-c)$.
By strict concavity the maximum in B is at zero power for
$t\ge t_{\rm cr}$ and at positive power for $t<t_{\rm cr}$. The threshold is
independent of $\alpha$ and $s_p$ because only the reversible
pump slope enters Eq.~\eqref{eq:criterion}. The derivative of $t_{\rm cr}$ with respect to $r$ is $-\sqrt c\,(1-c)^2/[2\sqrt c+r(1+c)]^2$.
Consequently, $T_h t_{\rm cr}$ decreases from the arithmetic mean
of $T_h,T_c$ as $r\to0$ to their harmonic mean as $r\to\infty$.
For $s_e=1$ the critical temperature is their geometric mean,
$T_{m,\rm cr}^2=T_hT_c$.

The threshold can also be inferred from the engine alone.
Operate it between $T_h$ and $T_c$ as in A, keeping its LD
parameters fixed. Its maximum power occurs at $k_{\mathrm{A}}^*$ with
$g'(k_{\mathrm{A}}^*)=c$. At the transition $g'(k_0)=c$, so strict
concavity gives $k_0=k_{\mathrm{A}}^*$. In terms of the engine efficiency
$\eta_{\rm MP}^{(hc)}=1-ck_{\mathrm{A}}^*/g(k_{\mathrm{A}}^*)$ at that power
\cite{Esposito2010}, the critical temperature is
\begin{equation}
 T_{m,\rm cr}=T_h\frac{g(k_{\mathrm{A}}^*)}{k_{\mathrm{A}}^*}
             =\frac{T_c}{1-\eta_{\rm MP}^{(hc)}} .
 \label{eq:EMP}
\end{equation}
For a direct check, maximizing the work rate between $T_h$ and
$T_c$ yields $u_{e,+}^*=2(1+r\sqrt c)/(1-c)$ and
$u_{e,-}^*=r\sqrt c\,u_{e,+}^*$ by Eq.~\eqref{eq:contacts}.
Substitution in Eqs.~\eqref{eq:heats-a} and \eqref{eq:heats-b} gives
$\eta_{\rm MP}^{(hc)}=(1-c)(1+r\sqrt c)/(1+c+2r\sqrt c)$.
Equation~\eqref{eq:EMP} then reproduces Eq.~\eqref{eq:tcrit}.
The temperature $T_{m,\rm cr}$ separates maxima at zero and
positive power in B. The change of engine branch at
$y_\times^{\mathrm B}$ occurs for every $c<t<1$.

\subsection{Nonzero endpoint slope}

If $c<g'(k_0)$ in B, the optimal branch ends with
$q_0-y=(1+\ell-\ep_m)p+\ord(p^2)$. In C,
$q_0-y=(1+\ell)p+\ord(p^2)$ for all temperatures.
The cold uptake is $R(p)=(\ep_0-1)p+\ord(p^2)$, with
$\ep_0=\ep_m$ in B and $\ep_0=\ep_h$ in C. Substitution in
Eq.~\eqref{eq:optBC} gives
\begin{gather}
 G_{\mathrm{B}}=C_{\mathrm{B}}\delta_{\mathrm{B}}+\ord(\delta_{\mathrm{B}}^2),\qquad
 C_{\mathrm{B}}=\frac{\ep_m-1}{1+\ell-\ep_m},
 \label{eq:linB}
\\
 G_{\mathrm{C}}=C_{\mathrm{C}}\delta_{\mathrm{C}}+\ord(\delta_{\mathrm{C}}^2),\qquad
 C_{\mathrm{C}}=\frac{\ep_h-1}{1+\ell}.
 \label{eq:linC}
\end{gather}
A vanishing work rate therefore leads to a linear gain only if the
load changes to first order in $p$.

\subsection{Critical endpoint and interior maximum in B}

At $c=g'(k_0)$ the linear term in $q_0-y$ vanishes. Set $p_0=0$
in this case and use the positive maximizer $p_0$ when $c>g'(k_0)$.
In both cases $U_{\mathrm{B}}''(p_0)=q_+''(p_0)+f''(p_0)<0$.
The largest admissible root is on the side $p\ge p_0$, with
\begin{equation}
 p_y-p_0=\sqrt{\frac{2y_{\mathrm{B}}^*}{-U_{\mathrm{B}}''(p_0)}}\sqrt{\delta_{\mathrm{B}}}
 +\ord(\delta_{\mathrm{B}}).
 \label{eq:root}
\end{equation}
Since $d=y-R(p_y)$ and $d^*=q_+(p_0)$, the relative gain is
\begin{subequations}\label{eq:Bsqrt}
\begin{align}
 G_{\mathrm{B}}&=C_{\mathrm{B}}\sqrt{\delta_{\mathrm{B}}}+\ord(\delta_{\mathrm{B}}), \label{eq:Bsqrt-a}\\
 C_{\mathrm{B}}&=\frac{f'(p_0)-1}{q_+(p_0)}
 \sqrt{\frac{2y_{\mathrm{B}}^*}{-U_{\mathrm{B}}''(p_0)}} . \label{eq:Bsqrt-b}
\end{align}
\end{subequations}
Here $C_{\mathrm{B}}$ denotes the leading coefficient in the applicable regime.
At criticality the expansion is one-sided and $\psi_{\mathrm{B}}^*=1$. For
$s_e=s_p=1$ and $c=t^2$, the two curvatures in $U_{\mathrm{B}}''(0)$ give
$-8(t+1/\alpha)/(1-t)^3$, hence
\begin{equation}
 C_{\mathrm{B}}=\frac{t}{\sqrt{t+1/\alpha}} .
 \label{eq:critical}
\end{equation}
Equation~\eqref{eq:linB} cannot be extrapolated through this point.
Whereas $C_{\mathrm A}$ involves the curvature of the power
maximum, Eq.~\eqref{eq:Bsqrt-b} involves the curvature of the
load on the larger-draw branch. The two square-root laws in
B can be distinguished by the limiting COP. It is unity at
the critical endpoint and exceeds unity at an interior maximum.

\subsection{Crossover near the critical temperature}\label{sec:cross}

The linear coefficient in Eq.~\eqref{eq:linB} diverges as
$t$ approaches $t_{\rm cr}$ from above. To see what replaces
the linear approximation at a small but fixed load loss, keep
$c,\alpha,s_e,s_p$ fixed and vary $t$ near $t_{\rm cr}$.
Let $p_0$ denote the power at maximum heating load, with
$p_0=0$ for $t\ge t_{\rm cr}$. Write
$\Delta_{\mathrm B}=y_{\mathrm B}^*-y=y_{\mathrm B}^*\delta_{\mathrm B}$
and $u=p_y-p_0\ge0$ on the optimal branch near maximum load.
Define the slope magnitude and curvature there by
\begin{equation}
 \mu=-U_{\mathrm B}'(p_0)\ge0,\qquad
 \nu=-U_{\mathrm B}''(p_0)>0 .
 \label{eq:munu}
\end{equation}
Only the zero-power maximum with $t>t_{\rm cr}$ has $\mu>0$.
Taylor expansion gives
\begin{equation}
 \Delta_{\mathrm B}=\mu u+\tfrac12\nu u^2+\ord(u^3).
 \label{eq:crossseries}
\end{equation}
For $\Delta_{\mathrm B}>0$ let $u_0$ be the positive root
after dropping the remainder. The result for the power and
the relative gain is
\begin{gather}
 u_0=\frac{2\Delta_{\mathrm B}} {\mu+\sqrt{\mu^2+2\nu\Delta_{\mathrm B}}},\qquad
 u=u_0+\ord(u_0^2),
 \label{eq:crossroot}
\\
 G_{\mathrm B}=\frac{R_{\mathrm B}'(p_0)}{q_+(p_0)}\,u_0+
 \ord(u_0^2).
 \label{eq:crossgain}
\end{gather}
Set $u_0=0$ at zero loss.

To establish uniformity, note first that $p_0\to0$ as
$t\to t_{\rm cr}$. This follows from continuity and uniqueness of
the maximum of $U_{\mathrm B}$ on $[0,\pstar]$, with $\pstar$
continuous and positive. Near $p=0$ the two boundaries are analytic
in $(p,t)$. In Eq.~\eqref{eq:param-a}, $-H'$ has nonzero derivative
both at $\lambda=c$ for the engine and at $\lambda=1$ for the
pump [Eq.~\eqref{eq:hpp}]. The inversions of $F$ and $w$ in Eqs.~\eqref{eq:engine}
and \eqref{eq:pump} are regular since $g'(k_0)<t$ and $w'(0)>0$.
Here analyticity at an endpoint refers to the local extension
of the formulas. Only $p\ge0$ is physical.

Thus third derivatives are bounded and $-U_{\mathrm B}''\ge b>0$
in a fixed neighborhood of the critical point. Integrating this
bound from $p_0$ gives $\Delta_{\mathrm B}\ge b u^2/2$ there.
Strict concavity keeps the selected root in this neighborhood
for all sufficiently small losses, uniformly in $t$. Subtracting
the quadratic equation for $u_0$ from Eq.~\eqref{eq:crossseries}
gives
\begin{equation}
 (u-u_0)\left[\mu+\tfrac12\nu(u+u_0)\right]=\ord(u^3).
 \label{eq:crossremainder}
\end{equation}
The bracket is at least $bu/2$. Hence $|u-u_0|\le C u^2$
with a constant $C$ independent of $t$ in this neighborhood.
For $Cu\le1/2$ we have $u\le2u_0$, which proves the uniform
$\ord(u_0^2)$ error in Eq.~\eqref{eq:crossroot}, including
$\mu=0$.

For the gain, expand
$\psi_{\mathrm B}=1+R_{\mathrm B}/q_+$ along the larger-draw
branch. At fixed $t$ the initial slope is
\begin{equation}
 \left.\frac{\partial G_{\mathrm B}}{\partial u}\right|_{u=0^+}
 =\frac{R_{\mathrm B}'(p_0)}{q_+(p_0)}
 +\frac{\mu R_{\mathrm B}(p_0)}{q_+(p_0)y_{\mathrm B}^*}.
 \label{eq:gainderivative}
\end{equation}
The second term vanishes on both sides of the transition.
At an interior maximum $\mu=0$, and at the endpoint
$R_{\mathrm B}(0)=0$.

For $t>t_{\rm cr}$ we have $y_{\mathrm B}^*=q_0$. A natural
scale for the fractional load loss is
\begin{equation}
 \delta_{\rm cr}=\frac{\mu^2}{2\nu q_0}.
 \label{eq:width}
\end{equation}
For $\delta_{\mathrm B}\ll\delta_{\rm cr}$,
$u_0\simeq\Delta_{\mathrm B}/\mu$ recovers
Eq.~\eqref{eq:linB}. For
$\delta_{\rm cr}\ll\delta_{\mathrm B}\ll1$ the square-root
term controls the gain. At and below $t_{\rm cr}$,
$\mu=0$ and Eq.~\eqref{eq:crossgain} reduces to
Eq.~\eqref{eq:Bsqrt-a}.

The width of the linear regime follows from
Eqs.~\eqref{eq:criterion} and \eqref{eq:implicit}.
On the linear side,
\begin{equation}
 \mu=\frac{t(\lambda_0-c)}{(t-\lambda_0)(t-c)},\qquad
 \lambda_0=\mathcal T^{-1}(t).
 \label{eq:warmslope}
\end{equation}
Since $\mathcal T'(c)>0$, we obtain, as $t\downarrow t_{\rm cr}$,
\begin{equation}
 \mu\sim\frac{t_{\rm cr}(t-t_{\rm cr})} {(t_{\rm cr}-c)^2\mathcal T'(c)},\qquad
 \delta_{\rm cr}\propto(t-t_{\rm cr})^2 .
 \label{eq:widthpower}
\end{equation}
Thus a measurement at any fixed small load loss eventually
leaves the linear regime as the temperature is lowered.
For $t>t_{\rm cr}$ introduce the scaled loss $z$ and gain $W$,
\begin{equation}
 z=\frac{\delta_{\mathrm B}}{\delta_{\rm cr}},\qquad
 W=\frac{\nu q_0}{\mu R_{\mathrm B}'(0)}G_{\mathrm B}.
 \label{eq:collapsevars}
\end{equation}
At fixed $z$ as $t\downarrow t_{\rm cr}$,
$u_0=\mu(\sqrt{1+z}-1)/\nu$. Hence
\begin{equation}
 W=\sqrt{1+z}-1+\ord(\mu).
 \label{eq:collapse}
\end{equation}
The estimate is uniform for bounded $z$, since the remainder
after rescaling Eq.~\eqref{eq:crossgain} is of order
$\mu(\sqrt{1+z}-1)^2$. The dissipation ratios and pump size
set the scales in Eq.~\eqref{eq:collapsevars}. They drop out of
the limiting curve.

\subsection{Maximum load and COP across the critical temperature}
\label{sec:thermal}

We now operate at maximum load and vary $t$ at fixed
$c,\alpha,s_e,s_p$. In B the maximum zero-work load $q_0(t)$ itself
changes with $t$. The quantity that measures the benefit of
running the pump is therefore $y_{\mathrm B}^*(t)-q_0(t)$,
with both terms evaluated at the same temperature.
Write $U(p,t)=q_+(p,t)+R_{\mathrm B}(p,t)$ and define
\begin{equation}
 \vartheta=t_{\rm cr}-t,\qquad
 a_{\rm cr}=\frac{t_{\rm cr}} {(t_{\rm cr}-c)^2\mathcal T'(c)}>0 .
 \label{eq:tempdef}
\end{equation}
We use subscripts $p,t$ on $U$ for partial derivatives.
The slope at zero power changes sign at $t_{\rm cr}$.
In contrast, $\mu$ in Eq.~\eqref{eq:munu} is evaluated
at the constrained maximum and vanishes throughout the
interior regime.
In fact, Eqs.~\eqref{eq:criterion} and \eqref{eq:implicit} give
\begin{equation}
\begin{split}
 U_p(0,t)&=\frac{t[c-\lambda_0(t)]}
 {(t-\lambda_0(t))(t-c)}\\
 &=a_{\rm cr}\vartheta+\ord(\vartheta^2).
\end{split}
\label{eq:tempslope}
\end{equation}
Let $q_{\rm cr}=q_0(t_{\rm cr})>0$ and
$\nu_{\rm cr}=-U_{pp}(0,t_{\rm cr})$. From
Eqs.~\eqref{eq:qcurv} and \eqref{eq:fcurv-b},
\begin{equation}
 \nu_{\rm cr}=\frac{t_{\rm cr}}{(t_{\rm cr}-c)^3}
 \left[\frac{1}{H_{1,s_e}''(c)}
       +\frac{2c(1+\sqrt{s_p})^2}{\alpha}\right].
 \label{eq:tempcurv}
\end{equation}
The pump enters this curvature through its size and
dissipation ratio, although neither sets $t_{\rm cr}$.

By Eq.~\eqref{eq:tempcurv}, $U_{pp}(0,t_{\rm cr})<0$. The implicit function theorem
gives an analytic stationary point $\widehat p(t)$ of the
extended function near the transition. It passes through zero
at $t_{\rm cr}$. Differentiating
$U_p(\widehat p(t),t)=0$ there yields
$\widehat p'(t_{\rm cr})=-a_{\rm cr}/\nu_{\rm cr}$.
Strict concavity and $p\ge0$ select
$p_0=\max\{0,\widehat p(t)\}$. For $t\ge t_{\rm cr}$ the result
is exactly $p_0=0$, $y_{\mathrm B}^*=q_0(t)$, and
$\psi_{\mathrm B}^*=1$. If both machines must remain active,
this load is a supremum and the COP is its limiting value.

On the colder side, $\vartheta>0$, the stationary point
is physical. With $p_0=\ord(\vartheta)$ we have
\begin{align}
 U(p_0,t)-U(0,t)
 &=a_{\rm cr}\vartheta p_0-\tfrac12\nu_{\rm cr}p_0^2
   +\ord(\vartheta^3), \label{eq:coldload}\\
 R_{\mathrm B}(p_0,t)
 &=\frac{c}{t_{\rm cr}-c}\,p_0+\ord(\vartheta^2). \label{eq:colduptake}
\end{align}
Equation~\eqref{eq:colduptake} uses the reversible pump slope at zero power.
Since $q_+(p_0,t)=q_{\rm cr}+\ord(\vartheta)$ and
$\psi_{\mathrm B}^*-1=R_{\mathrm B}(p_0,t)/q_+(p_0,t)$,
we obtain, as $\vartheta\downarrow0$,
{\thickmuskip=3mu\medmuskip=2mu
\begin{gather}
 p_0=\frac{a_{\rm cr}}{\nu_{\rm cr}}\vartheta+ \ord(\vartheta^2),\enspace
 y_{\mathrm B}^*-q_0(t) =\frac{a_{\rm cr}^2}{2\nu_{\rm cr}}\vartheta^2+ \ord(\vartheta^3), \label{eq:temppower}\\
 \psi_{\mathrm B}^*-1 =\frac{c\,a_{\rm cr}}{(t_{\rm cr}-c)\nu_{\rm cr}q_{\rm cr}} \vartheta+\ord(\vartheta^2). \label{eq:tempcop}
\end{gather}
}
At the threshold the initial increase in cold uptake
exactly compensates the loss of engine intake.
Just below it, the initial slope of the load is of order
$\vartheta$. It falls to zero over a power interval of order
$\vartheta$. Integrating the slope gives a quadratic increase
in load, while the COP retains the first-order gain in cold uptake.

Both branches are analytic up to the threshold and $q_0(t)$
is smooth across it. Thus the first derivative of the maximum
load is continuous. Its second derivative on the colder side
exceeds that on the warmer side by
$a_{\rm cr}^2/\nu_{\rm cr}$. The COP at maximum load is
continuous, with a negative left derivative given by minus
the coefficient in Eq.~\eqref{eq:tempcop} and a zero right
derivative. All these derivatives are with respect to $t$.

The two temperature scans can be compared without fitting
any coefficients. For equal offsets $\vartheta>0$, write
$t_\pm=t_{\rm cr}\pm\vartheta$. By Eq.~\eqref{eq:tempslope},
$\mu(t_+)=a_{\rm cr}\vartheta+\ord(\vartheta^2)$, and
smoothness gives $\nu(t_+)=\nu_{\rm cr}+\ord(\vartheta)$.
Equations~\eqref{eq:width} and \eqref{eq:temppower} then give
\begin{equation}
\begin{split}
 \frac{y_{\mathrm B}^*(t_-)-q_0(t_-)}{q_0(t_-)}
 &=\delta_{\rm cr}(t_+)+\ord(\vartheta^3)\\
 &=\frac{a_{\rm cr}^2}{2\nu_{\rm cr}q_{\rm cr}}
     \vartheta^2+\ord(\vartheta^3).
\end{split}
\label{eq:equalwidth}
\end{equation}
Thus the fractional excess load below the threshold predicts the
crossover scale above it to leading order. The equality of the
coefficients refers to the normalization in Eq.~\eqref{eq:width}.
Rescaling the crossover width changes its coefficient but leaves
the quadratic dependence on temperature intact.

\subsection{Exact temperature dependence at unit dissipation ratios}
\label{sec:exactT}

For $s_e=s_p=1$ the temperature dependence can be found
in closed form at any $\alpha>0$. Put $r_T=\sqrt c=t_{\rm cr}$
and consider $c<t<r_T$. At the interior maximum,
$\Phi_L(k)=0$ in Eq.~\eqref{eq:Phi} and
$\partial_k\Phi_L(k)=0$. Indeed, a positive value of
$\Phi_L$ would persist at a slightly larger load, and both
machines have positive currents. Thus $g'(k)=cH_p'(v_p)$,
where $v_p=L-k$. With $x=1+4k$ this gives
$1+4v_p/\alpha=r_T x$. Substitution into the heat balance
yields
{\thickmuskip=3mu\medmuskip=2mu
\begin{equation}
 t(1+\alpha r_T)x^2-[1+\alpha c+t(1+\alpha)]x
 +1+\alpha r_T=0 .
 \label{eq:tempquad}
\end{equation}
}
At $x=1/r_T$ the polynomial in Eq.~\eqref{eq:tempquad} equals
$(1-r_T)(t-r_T)/r_T^2<0$ and at $x=1/t$ it equals
$\alpha(1-r_T)(r_T-t)/t>0$. Only the larger root lies in
$1/r_T<x<1/t$, where $v_p>0$ and $p_0>0$.
Define $B_T=1-t+\alpha(t-c)$ and
$D_T=\sqrt{B_T^2+4\alpha\vartheta^2}$. The larger root is
$[1+\alpha c+t(1+\alpha)+D_T]/[2t(1+\alpha r_T)]$.
Using $p_0=g(k)-tk$, $y_{\mathrm B}^*=t(k+v_p)$, and
$\psi_{\mathrm B}^*=y_{\mathrm B}^*/g(k)$ then gives
\begin{subequations}\label{eq:tempexact}
\begin{gather}
 p_0=\frac{\alpha(1-r_T)\vartheta}{4(1+\alpha r_T)},\quad
 y_{\mathrm B}^*-q_0(t) =\frac{\alpha\vartheta^2}{2(D_T+B_T)}, \label{eq:tempexact-a}\\
 \psi_{\mathrm B}^*-1=\frac{2\alpha r_T\vartheta}{D_T+B_T}. \label{eq:tempexact-b}
\end{gather}
\end{subequations}
Here $q_0(t)=(1-t)/4$. As $t\uparrow r_T$, both $B_T$
and $D_T$ tend to $(1-r_T)(1+\alpha r_T)$, reproducing
Eqs.~\eqref{eq:temppower} and \eqref{eq:tempcop}.
For $t\ge r_T$ the zero-power solution applies.

\subsection{A common amplitude for two measurements}
\label{sec:amplitude}

For arbitrary positive $s_e,s_p,\alpha$, one can compare
two ways of increasing the COP above unity without defining a
crossover width. First, approach $t_{\rm cr}$ from below while
operating at maximum load. At each $t$ measure the fractional
excess over the zero-work load at that same temperature,
\begin{equation}
 \zeta(t)=\frac{y_{\mathrm B}^*(t)-q_0(t)}{q_0(t)} .
 \label{eq:excess}
\end{equation}
Second, keep $t=t_{\rm cr}$ and reduce the load by a fraction
$\delta_{\mathrm B}$ of $q_{\rm cr}$. The reference COP for
this measurement is $\psi_{\mathrm B}^*(t_{\rm cr})=1$.

Write $C_{\mathrm B,{\rm cr}}$ for the coefficient in
Eq.~\eqref{eq:Bsqrt-b} at $t=t_{\rm cr}$. The two measurements
give the same amplitude,
\begin{equation}
\begin{split}
 \lim_{t\uparrow t_{\rm cr}}
 \frac{\psi_{\mathrm B}^*(t)-1}{\sqrt{\zeta(t)}}
 &=\left.\lim_{\delta_{\mathrm B}\downarrow0}
 \frac{G_{\mathrm B}}{\sqrt{\delta_{\mathrm B}}}
 \right|_{t=t_{\rm cr}}\\
 &=C_{\mathrm B,{\rm cr}}=
 \frac{c}{t_{\rm cr}-c}
 \sqrt{\frac{2}{\nu_{\rm cr}q_{\rm cr}}}.
\end{split}
\label{eq:amplitude}
\end{equation}
Indeed, Eq.~\eqref{eq:temppower} gives
$\sqrt{\zeta}=a_{\rm cr}\vartheta/\sqrt{2\nu_{\rm cr}q_{\rm cr}}
+\ord(\vartheta^2)$ on the colder side. Eliminating $\vartheta$
from Eq.~\eqref{eq:tempcop} then yields
$\psi_{\mathrm B}^*-1=C_{\mathrm B,{\rm cr}}\sqrt{\zeta}
+\ord(\zeta)$. The same coefficient follows directly from
Eq.~\eqref{eq:Bsqrt-b} using $p_0=0$ and
$R_{\mathrm B}'(0)=c/(t_{\rm cr}-c)$ at criticality.
The factor $a_{\rm cr}$ cancels. Both measurements probe
the load curvature and the initial slope of the cold heat
current at the same zero-work point.

\begin{figure*}[t]
\centering
\includegraphics[width=.96\textwidth]{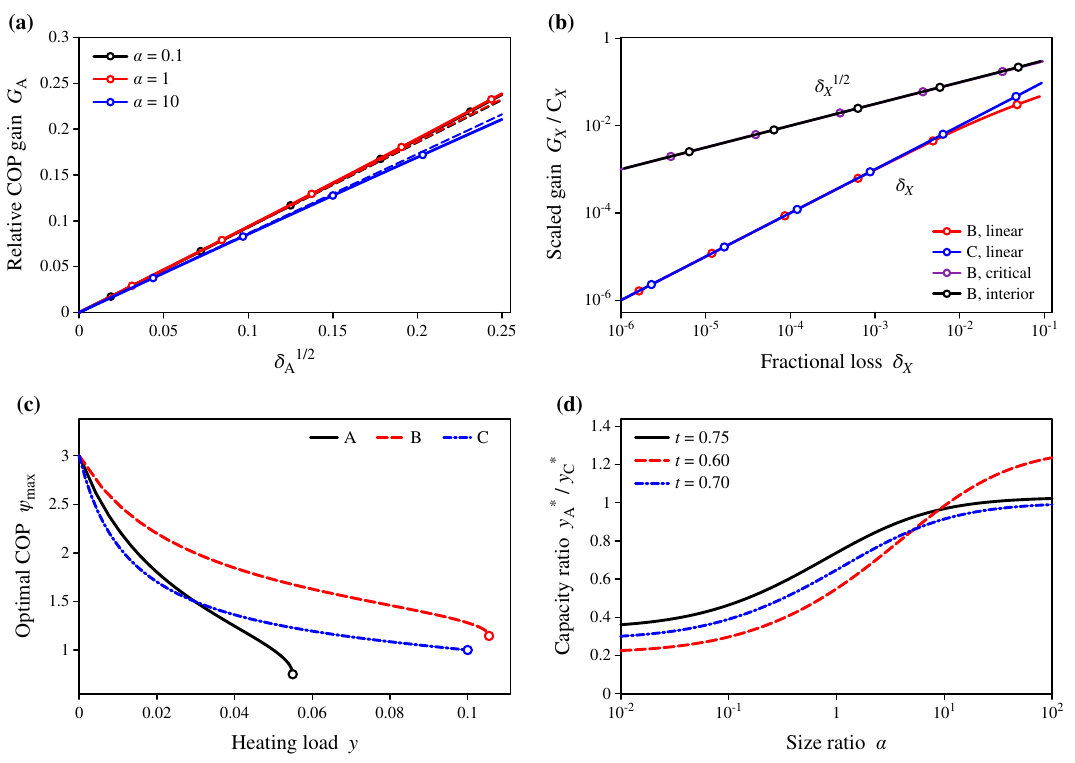}
\caption{Load dependence for $s_e=s_p=1$. Unless varied, $\alpha=1$,
$c=0.5$, and $t=0.75$. (a) Relative gain in A for three pump sizes.
Dashed lines show the leading term in Eq.~\eqref{eq:sqrt}. (b) Relative gains divided by
their leading coefficients. The two linear cases use the default temperatures. The critical and interior B curves use $(c,t)=(0.5625,0.75)$
and $(0.5,0.6)$, respectively. The two groups approach
$\delta_X$ and $\sqrt{\delta_X}$ at small fractional loss.
(c) Maximum COP at $t=0.6$. (d) Capacity of A relative to C
as a function of pump size for three values of $t$ at $c=0.5$.}
\label{fig:limits}
\end{figure*}

\section{Numerical results}\label{sec:results}
\subsection{Independent optimization over the contact times}\label{sec:validation}

We checked the predicted COP by varying all four contact times
without imposing either machine's optimal operating curve.
For $j=e,p$ we used the reduced cycle frequency
$n_j=1/(u_{j,+}+u_{j,-})$ and the fraction
$\phi_j=n_j u_{j,+}$ spent at the hotter contact.
Let $Y$ denote the trial heating load and $p_e$ and $p_p$ the
power produced and consumed, all in units of $S$.
To minimize $d$ at prescribed $y$, we formed
$\mathcal L=d-\lambda_y(Y-y)-\lambda_w(p_e-p_p)$.
Collecting terms from Eqs.~\eqref{eq:heats-a} and \eqref{eq:heats-b} and Table~\ref{tab:currents}
defines the coefficients $a_j$ and $b_{j,\pm}$ in
\begin{equation}
 \mathcal L=\lambda_y y+\sum_{j=e,p}\left[
 a_j n_j+n_j^2\left(\frac{b_{j,+}}{\phi_j}
 +\frac{b_{j,-}}{1-\phi_j}\right)\right].
 \label{eq:lagrangian}
\end{equation}
All four $b_{j,\pm}$ were positive at the computed solutions.
For such multipliers $\mathcal L$ is convex in the four variables
because $n^2/v$ is convex for $v>0$.
A feasible stationary point then minimizes $d$ globally since
$\mathcal L=d$ at every feasible point.

We solved the two balances and the four stationarity equations
by Newton's method with an analytic Jacobian. After canceling
$n_j^2$ in $\partial_{\phi_j}\mathcal L=0$, we could start at
$n_j=0$, $\phi_j=(1+\sqrt{s_j})^{-1}$,
$\lambda_y=(t-c)/[t(1-c)]$, and $\lambda_w=1/(1-c)$.
We checked positivity of the contact times, heat currents,
and matched power. Independently, we solved the balances by Newton's
method on the entropy-current boundaries [Eqs.~\eqref{eq:param-a} and \eqref{eq:param-b}].
We initialized the square roots of both supporting slopes at
unity to follow the branch connected to zero load.
We implemented both calculations in Wolfram Language, using 80-digit inputs and a tolerance of
$10^{-24}$ on the largest absolute residual. In the boundary calculation
we divided the load residual by $t$.

Table~\ref{tab:validation} gives 16 comparisons. We also tested
B at $(c,t,y)=(0.5,0.6,0.103)$ and $(0.5625,0.75,0.062)$
and all three configurations at $(0.5,0.75,0.006)$ with
$(\alpha,s_e,s_p)=(0.4,10,0.01)$. Otherwise $\alpha=s_e=s_p=1$.
In all 21 cases the absolute COP difference was below $10^{-20}$
and the absolute power and load residuals were below $10^{-23}$.

\begin{table}[t]
\caption{Maximum COP at prescribed load for
$c=1/2$, $t=3/4$, and
$\alpha=s_e=s_p=1$.
Boundary and direct calculations agree to four significant figures.
A dash denotes a load beyond the capacity of A. The last two rows
test the larger-draw branch in both B and C.}
\label{tab:validation}
\centering
\begin{tabular*}{\columnwidth}{@{\extracolsep{\fill}}S[table-format=1.6] S[table-format=1.4] *{2}{S[table-format=1.3]}@{}}
\toprule
{$y$} & {$\psi_{\mathrm{A},\max}$} & {$\psi_{\mathrm{B},\max}$} & {$\psi_{\mathrm{C},\max}$}\\
\midrule
0.002000 & 1.461 & 1.484 & 1.462\\
0.01000 & 1.319 & 1.425 & 1.343\\
0.02500 & 1.092 & 1.327 & 1.198\\
0.04000 & 0.8538 & 1.232 & 1.103\\
0.05000 & {---} & 1.159 & 1.053\\
0.06000 & {---} & 1.053 & 1.010\\
\bottomrule
\end{tabular*}
\end{table}

\begin{figure*}[t]
\centering
\includegraphics[width=.96\textwidth]{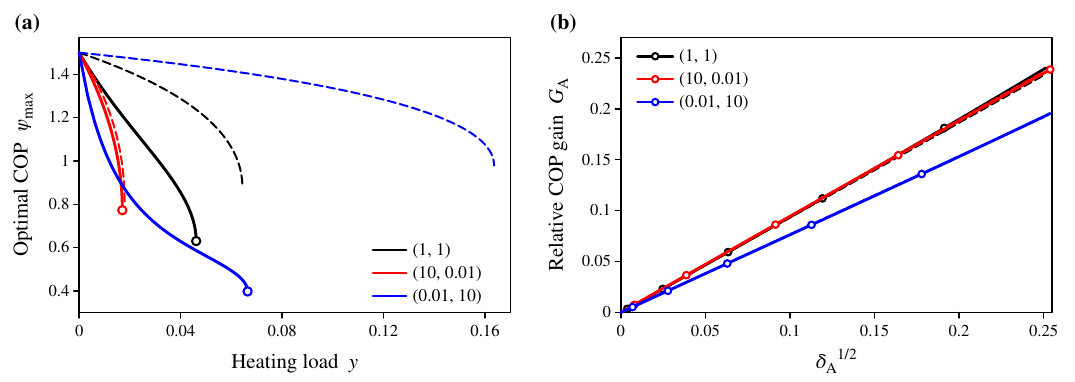}
\caption{Configuration A for the indicated pairs $(s_e,s_p)$ at
$c=1/2$, $t=3/4$, and $\alpha=1$. (a) Optimal COP (solid) and the
bound for a reversible pump with the same engine (dashed).
Circles mark the actual endpoints. (b) Relative gain and its
leading term from Eq.~\eqref{eq:sqrt} (dashed).}
\label{fig:sigma}
\end{figure*}

\subsection{Maximum COP and attainable heating loads}

For the parameters in Table~\ref{tab:validation}, $T_c/T_m=2/3$ and
$\psi_{\rev}=3/2$. In Fig.~\ref{fig:pf}(a), A terminates at
$y_{\mathrm{A}}^*\simeq0.04613$ with $\psi_{\mathrm{A}}^*\simeq0.6299$, while B and C
approach the zero-power endpoint $y^*=0.0625$ with
$\psi^*=1$. The efficiency branches
meet at maximum power [Fig.~\ref{fig:switch}(a)]. This smooth power
maximum [Eq.~\eqref{eq:turn}] occurs at $y_\times^{\mathrm{C}}\simeq0.02901$
and $y_\times^{\mathrm{B}}\simeq0.04102$ [Fig.~\ref{fig:pf}(b)].
At $y=0.04$ the HE has switched branches only in C.
At this same load the COPs of A, B, and C are $0.8538$,
$1.232$, and $1.103$, respectively. Thus A already requires
more source heat than direct heating, although it has yet to
reach its maximum load. The near coincidence of A and C at low load follows from their
identical first corrections to the reversible COP for these
parameters (Appendix~\ref{app:small}).

\subsection{Two engine settings at the same power}\label{sec:example}

Consider B at $y=0.05$, above the switch. For unit
dissipation ratios the two roots at a prescribed power obey
$4tk^2-(1-t-4p)k+p=0$. On the larger-draw branch we solve
$tk+f_{\mathrm{B}}(g(k)-tk)=y$ on $[k^*,k_0]$ using Eq.~\eqref{eq:hp1-b}.
For the present temperatures the load increases throughout
this interval. The solution $k_+$ determines $p_y=g(k_+)-tk_+$.
The other root is $k_-=(1-t-4p_y)/(4t)-k_+$.
The source draw is $p_y+tk_\pm$ and the largest load at that
setting is $tk_\pm+f_{\mathrm{B}}(p_y)$.

\begin{table}[t]
\caption{Two engine settings at the same power $p_y\simeq0.004039$
in B. The pump delivers $m=f_{\mathrm{B}}(p_y)\simeq0.01092$ in both
rows. Only the second setting can supply the target load $y=0.05$.}
\label{tab:samepower}
\centering
\begin{tabular*}{\columnwidth}{@{\extracolsep{\fill}}c *{3}{S[table-format=1.5]} S[table-format=1.3]@{}}
\toprule
Root & {$q$} & {$\eta$} & {$y$} & {$\psi_{\mathrm{B}}$}\\
\midrule
$k_-$ & 0.02342 & 0.1725 & 0.03029 & 1.294\\
$k_+$ & 0.04312 & 0.09366 & 0.05000 & 1.159\\
\bottomrule
\end{tabular*}
\end{table}

The two COPs in Table~\ref{tab:samepower} refer to different
heating loads. Raising $\eta$ from $0.09366$ to
$0.1725$ at fixed power reduces the largest attainable load
to $0.03029$ [Fig.~\ref{fig:switch}(b)]. The apparent increase
in COP to $1.294$ comes at a fractional shortfall of $0.3941$
in the required heat supply. The constrained optimum is $1.159$.

\begin{figure*}[t]
\centering
\includegraphics[width=.96\textwidth]{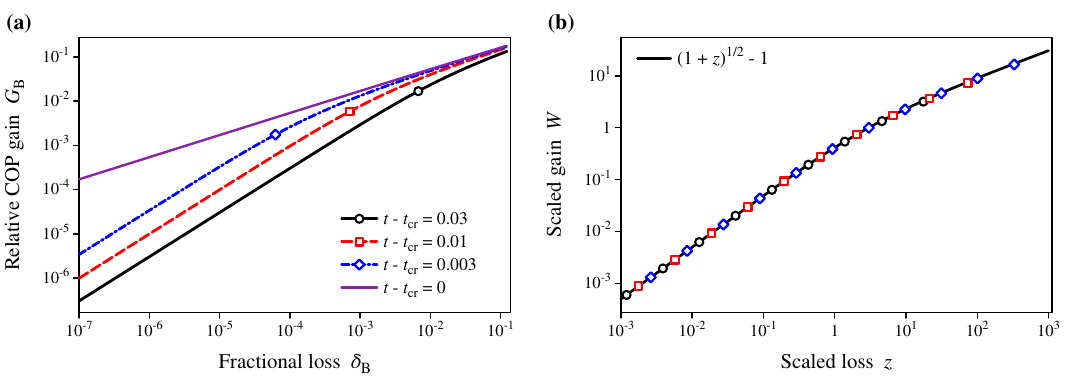}
\caption{Crossover in B for $c=1/2$ and
$\alpha=s_e=s_p=1$. (a) Relative COP gain from the full
current boundaries. Symbols mark $\delta_{\mathrm B}=\delta_{\rm cr}$
for the three temperatures above $t_{\rm cr}=\sqrt c$.
The purple curve is at $t=t_{\rm cr}$.
(b) Scaled data from the same three noncritical curves,
using Eq.~\eqref{eq:collapsevars}. The solid line is the
limiting function in Eq.~\eqref{eq:collapse}. Both axes
in each panel are logarithmic.}
\label{fig:cross}
\end{figure*}

\begin{figure*}[t]
\centering
\includegraphics[width=.96\textwidth]{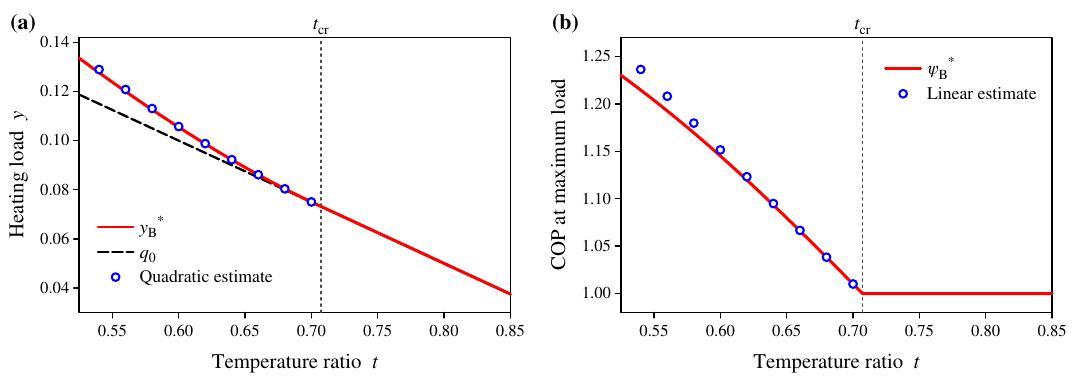}
\caption{Maximum load in B and the corresponding COP for
$c=1/2$ and $\alpha=s_e=s_p=1$. The vertical dotted lines
mark $t_{\rm cr}=\sqrt c$. (a) The maximum load (solid)
meets the zero-work load $q_0=(1-t)/4$ (dashed) tangentially
and coincides with it for $t\ge t_{\rm cr}$.
(b) The COP at maximum load has a kink at $t_{\rm cr}$.
For $\vartheta=t_{\rm cr}-t>0$, open circles give the leading
approximations $q_0+\vartheta^2/2$ in (a) and
$1+\sqrt{2}\,\vartheta$ in (b).}
\label{fig:temperature}
\end{figure*}

\subsection{Behavior near the load limits}

For the reference temperatures and $\alpha=1$, the HE contribution
in A is $K_e\simeq 0.8409$, and the HP gives
$\kappa(y_{\mathrm{A}}^*)\simeq 0.2272$. Hence $C_{\mathrm{A}}\simeq 0.9315$.
Figure~\ref{fig:limits}(a) shows the dependence on pump size.
At these temperatures, Eqs.~\eqref{eq:linB} and \eqref{eq:linC}
give slopes $2$ and $1/4$ for B and C, respectively.
At $c=0.5625$ and $t=0.75$, the B maximum still occurs at zero
work, but the gain becomes proportional to $\sqrt{\delta_{\mathrm{B}}}$ with
$C_{\mathrm{B}}\simeq 0.5669$. The rescaled gains follow two distinct
power laws [Fig.~\ref{fig:limits}(b)].

For $c=0.5$ and $t=0.6$, we have $c>t^2$. In this case
$p_0\simeq 0.004594$, $y_{\mathrm{B}}^*\simeq 0.1055$, $\psi_{\mathrm{B}}^*\simeq 1.145$, and
$C_{\mathrm{B}}\simeq 0.5221$. The HE operates on its larger-draw branch.
The COP curves for A and C cross near $y=0.02975$
[Fig.~\ref{fig:limits}(c)]. Increasing $\alpha$ raises
$y_{\mathrm{A}}^*$ towards the reversible-pump bound but leaves
$y_{\mathrm C}^*=q_0=(1-t)/4$ unchanged [Fig.~\ref{fig:limits}(d)].

In Fig.~\ref{fig:sigma}, the pairs $(s_e,s_p)=(1,1),(10,0.01)$,
and $(0.01,10)$ give $K_e\simeq0.8409$, $0.9248$, and $0.7001$,
respectively. The corresponding $C_{\mathrm A}$ values are
$0.9315$, $0.9465$, and $0.7668$. The largest capacity is
nearly four times the smallest.

\subsection{Resolution of the linear regime}

Figure~\ref{fig:cross}(a) shows why the exponent can be
difficult to measure near the transition in B. For
$s_e=s_p=\alpha=1$ and $c=1/2$, Eqs.~\eqref{eq:etaopt1} and
\eqref{eq:hp1-b} give, on the zero-power side,
\begin{equation}
 \mu=\frac{t^2-c}{(1-t)(t-c)},\qquad
 \nu=\frac{8t}{(1-t)^3}+\frac{8tc}{(t-c)^3}.
 \label{eq:unitcrossover}
\end{equation}
For $t-t_{\rm cr}=0.03,0.01,0.003$ the crossover scales are
$6.735\times10^{-3}$, $7.123\times10^{-4}$, and
$6.232\times10^{-5}$, respectively. A fractional loss of
$10^{-3}$ therefore lies below the first crossover and above
the last one.

For Fig.~\ref{fig:cross}(b) index the three offsets above by
$i=0,1,2$, respectively. We sampled powers using
Eq.~\eqref{eq:crossroot} with
\begin{equation}
 \log_{10}z_{\rm trial}=-2.92+0.17i+0.51j,\qquad
 j=0,\ldots,8+i .
 \label{eq:trials}
\end{equation}
Specifically, $p=\mu(\sqrt{1+z_{\rm trial}}-1)/\nu$.
We then calculated both plotted coordinates, including the
actual $z$, from the full heat currents.
To avoid cancellation near criticality, let $d_q=q_0-q_+(p)$
and $m=f_{\mathrm B}(p)$. For these unit parameters,
the exact load loss can be written as
\begin{equation}
 q_0\delta_{\mathrm B}=\mu p+
 \frac{4d_q(d_q+p)}{1-t}+\frac{4mR_{\mathrm B}(p)}{t-c}.
 \label{eq:exactloss}
\end{equation}
This follows by subtracting the linear terms from
$d_q$ and $R_{\mathrm B}(p)$ in
$q_0-y=d_q-R_{\mathrm B}(p)$. We use
$G_{\mathrm B}=R_{\mathrm B}(p)/q_+(p)$ since
$\psi_{\mathrm B}^*=1$. For the 30 symbols in
Fig.~\ref{fig:cross}(b), the largest relative deviation
$|W/(\sqrt{1+z}-1)-1|$ from the limiting curve is $0.04219$.
No scale or exponent is fitted.

\begin{table}[t]
\caption{Signed deviations $100E$ at $z=10$ and $c=1/2$.
The column headings give $t-t_{\rm cr}$, with $t_{\rm cr}$
evaluated separately for each row. Positive entries indicate
a gain above the limiting curve.}
\label{tab:fixedz}
\centering
\begin{tabular*}{\columnwidth}{@{\extracolsep{\fill}}c S[table-format=-2.3] S[table-format=-1.4] S[table-format=-1.4]@{}}
\toprule
$(s_e,s_p,\alpha)$ & {$0.03$} & {$0.01$} & {$0.003$}\\
\midrule
$(1,1,1)$ & -2.828 & -1.742 & -0.6048\\
$(0.01,10,2)$ & -12.64 & -4.890 & -1.523\\
$(10,0.01,0.5)$ & 4.349 & 0.9929 & 0.2397\\
\bottomrule
\end{tabular*}
\end{table}

For a comparison at the same scaled loss, define the signed
relative deviation $E=W/(\sqrt{1+z}-1)-1$. At $z=10$
we prescribed $y=q_0(1-10\delta_{\rm cr})$ and determined the
optimal operating points. We used Eq.~\eqref{eq:param-a}
for each machine and solved $q+c z_p=y$ and
$t(k+v_p)=y$ for the two supporting slopes, selecting
the smaller $k$ if two roots were present. This calculation
uses the full LD boundaries at the prescribed load.
For the parameters of Fig.~\ref{fig:cross}, $|E|$ decreases
from $2.828$ to $1.742$ and $0.6048$ percent as
$t-t_{\rm cr}$ decreases from $0.03$ to $0.01$ and $0.003$,
respectively. Table~\ref{tab:fixedz} shows that the finite
temperature correction can have either sign even though the
limiting function is the same.

\subsection{Temperature dependence at maximum load}

Figure~\ref{fig:temperature} follows the maximum itself as the
intermediate temperature varies. For these parameters,
$B_T=1/2$ is independent of $t$. Equations~\eqref{eq:tempexact-a} and \eqref{eq:tempexact-b}
then give, for $\vartheta>0$,
\begin{align}
 y_{\mathrm B}^*-q_0(t)&=\frac{\sqrt{1+16\vartheta^2}-1}{16}
   =\tfrac12\vartheta^2+\ord(\vartheta^4), \label{eq:unitload}\\
 \psi_{\mathrm B}^*-1&=
 \frac{2\sqrt{2}\,\vartheta}{1+\sqrt{1+16\vartheta^2}}
   =\sqrt{2}\,\vartheta+\ord(\vartheta^3). \label{eq:unitcop}
\end{align}
The slope of the maximum load at $t_{\rm cr}$ is $-1/4$
on both sides. Its curvature falls from one to zero, while
the COP slope changes from $-\sqrt{2}$ to zero. The common
quadratic coefficient in Eq.~\eqref{eq:equalwidth} is
$4+2\sqrt{2}\simeq6.828$. For example, at offsets of $0.003$
the fractional excess load on the colder side and the
crossover scale on the warmer side, each divided by
$(0.003)^2$, are $6.759$ and $6.924$, respectively.

To check Eq.~\eqref{eq:amplitude}, we paired each temperature
$t=t_{\rm cr}-\vartheta$ with a load $q_{\rm cr}(1-\zeta)$ at
$t_{\rm cr}$. We computed $\zeta$ from Eq.~\eqref{eq:tempexact-a} and
solved $U_{\mathrm B}(p)=y$ [Eq.~\eqref{eq:B}] on the
larger-draw branch at the prescribed load. For $\vartheta=0.003$ the two ratios
in Eq.~\eqref{eq:amplitude}, in the order shown, are $0.544$
and $0.5401$. At $\vartheta=0.0003$ they are $0.5415$ and
$0.5411$, approaching the value $0.5412$ from
Eq.~\eqref{eq:critical}.

We can also recover the endoreversible example in Fig.~5 of
Ref.~\cite{Accadia1997}. The temperatures are
$(T_h,T_m,T_c)=(1000,294,280)\,\mathrm{K}$.
The pump receives $90\%$ of the total conductance and the
engine the remainder. Each machine divides its conductance
equally between its two contacts, so its effective conductance
is one quarter of its allocation. By the correspondence in
Sec.~\ref{sec:closed}, $s_e=s_p=1$ and $\alpha=9$.
Equations~\eqref{eq:switch} and \eqref{eq:tempexact-a} give
$y_\times^{\mathrm B}/y_{\mathrm B}^*=0.934$, consistent with
the estimate of $93\%$ in Ref.~\cite{Accadia1997} for operation
at maximum engine power.

\section{Discussion and conclusions}\label{sec:conclusions}

The three connections have the same reversible COP. At a
finite heating rate their performance depends on how the heat
supplied to the space is divided between the engine and the
pump. In A the pump supplies the entire load and its work
requirement fixes the optimal engine power. In B both machines
heat the space. In C the engine supplies the entire load and
the pump returns heat to the source. For the same LD parameters
and a common positive load, B minimizes the net heat drawn from
the source. B and C can tie at their common zero-work endpoint.
For each connection the minimum net input is strictly convex,
so the maximum COP decreases with load even as the engine
changes branches. Allowing different contact times on successive
cycles cannot improve this optimum. Even free reassignment of
the reservoirs between cycles cannot improve on B at a common
load if the entropy boundaries are unchanged
(Appendix~\ref{app:average}).

The distinction between heating and cooling is particularly
simple in B. At the switch the engine runs at maximum power
and the pump extracts its largest possible heat current from
the environment. A further increase in
the heating load must come from the engine. It then rejects
more heat while producing less work. In both B and C the engine
setting that maximizes the system COP above the switch has the
lowest efficiency at the matched positive power and the highest
efficiency compatible with the load in that connection. This
statement assumes that the heat reaches the space only through
the two machines.

The way the COP improves when the load is reduced depends
on the location of the maximum. The gain varies as the square
root of the load reduction in A and linearly in C. In B the
engine efficiency at maximum power between $T_h$ and $T_c$
sets the temperature at which the optimal pump stops at
maximum load [Eq.~\eqref{eq:EMP}]. At that temperature the
gain still follows a square-root law. Its amplitude can also
be determined by varying the temperature at maximum load
[Eq.~\eqref{eq:amplitude}]. The engine alone sets the threshold,
whereas both machines enter the amplitude through the curvature
in Eq.~\eqref{eq:tempcurv}. The fractional excess load below
the threshold predicts how rapidly the linear regime narrows
above it [Eq.~\eqref{eq:equalwidth}].

There are two distinct changes in the optimum. Raising the
load at fixed temperature moves the engine smoothly through
its maximum-power point [Eq.~\eqref{eq:turn}]. Varying the
temperature at maximum load brings the optimal work rate to
the boundary $p=0$. The capacity has a continuous slope
there, but the COP at capacity has a kink. This change is
a consequence of the constraint on the direction of work
transfer.

\subsection{Direct heating in parallel}\label{sec:bypass}

Chen and Andresen~\cite{ChenAndresen1995} compared the maximum
heating rate per unit area with direct conduction over the same
area. Here we allow the two routes to operate together.
In B or C, let an independent path carry a heat current
$0\le\rho\le\rho_{\max}$ in units of $S$ from
$T_h$ to $T_m$. The bypass requires no work, delivers all the heat
it draws, and leaves the machine parameters unchanged. Its entropy
production rate is $S\rho(1/T_m-1/T_h)$. At a total load
$0<y\le y_X^*+\rho_{\max}$ the machines supply $0\le y-\rho\le y_X^*$.
By Eq.~\eqref{eq:optBC} the minimum total draw at fixed $\rho$ is
\begin{equation}
 d_{\rm tot}=\rho+(y-\rho)-R_X(p_{y-\rho})=y-R_X(p_{y-\rho}),
 \label{eq:dby}
\end{equation}
with the machine contribution at zero load understood by continuity.
There is a direct interpretation of the switch in terms of
the source heat needed for an additional unit of heating.
At machine load $x$ in the interior of the feasible interval,
\begin{equation}
 \frac{\dd d_{X,\min}}{\dd x}
 =1-R_X'(p_x)\frac{\dd p_x}{\dd x}.
 \label{eq:marginal}
\end{equation}
This marginal input increases strictly by
Sec.~\ref{sec:convex}. It equals unity at $y_\times^X$
by Eq.~\eqref{eq:turn}. Above the switch it exceeds the
unit input required by direct heating, even while the
overall COP exceeds one. Thus the optimal machine load
is the point in
$[\max(0,y-\rho_{\max}),\min(y,y_X^*)]$ closest to the switch.
The resulting bypass current is
\begin{equation}
 \rho_{\rm opt}=\min\{\rho_{\max},\max(0,y-y_\times^X)\}.
 \label{eq:rho}
\end{equation}
For $y_\times^X<y\le y_X^*$ and $\rho_{\max}\ge y-y_\times^X$,
the machines stay at the switch. The source draw is then
$y-R_X(\pstar)<y-R_X(p_y)$. Define $\Delta d$ as the source draw
without a bypass minus the optimized draw with it. For
$\Delta y=y-y_\times^X\downarrow0$ and positive bypass
capacity, Eq.~\eqref{eq:turn} gives
\begin{equation}
\begin{split}
 \Delta d&=R_X(\pstar)-R_X(p_y)\\
 &=-\frac{R_X'(\pstar)g''(k^*)}{2t^2}(\Delta y)^2
   +\ord((\Delta y)^3).
\end{split}
\label{eq:saving}
\end{equation}
The coefficient is positive. Thus the fixed-path and bypass COP
curves share a tangent where they separate [Fig.~\ref{fig:switch}(c)]. For example, in B
at $y=0.05$ with the parameters of Table~\ref{tab:validation},
a bypass current of $0.008979$ reduces the draw from $0.04312$
to $0.04247$. Once $y>y_\times^X+\rho_{\max}$, the bypass is
saturated and the machines return to the larger-draw branch,
up to the limiting load $y_X^*+\rho_{\max}$.
While the machines stay at the switch, the optimized total
draw $y-R_X(\pstar)$ is affine in $y$. Strict convexity of
the machine input therefore does not extend to the total
input in that interval. The total COP still decreases there.

\subsection{Range of validity of the low-dissipation model}

If inverse-time dissipation is a slow-driving approximation, the optimal contact times must
lie within its range \cite{Zhang2020,Ma2021Validity}. At $q_0$
dissipation consumes all the reversible engine work. A lower
cutoff on the contact times could remove this endpoint or even
the switch. A different contact law may shift the threshold in
Eq.~\eqref{eq:tcrit}. The local exponents persist if the orders
of the first nonzero changes in load and COP are preserved.

The larger-draw branch can persist even when all four contacts
are long. Let $\Delta=1-t\downarrow0$ at fixed $c$, $\alpha$,
$s_e$, and $s_p$, with no bypass. In B and C, Appendix~\ref{app:small}
gives $F(k)=\Delta k-D_e k^2+\ord(k^3)$, where
$D_e=(1+\sqrt{s_e})^2$. The maximum and the positive zero of
$F$ therefore satisfy
\begin{equation}
 k^*=\frac{\Delta}{2D_e}+\ord(\Delta^2),\qquad
 k_0=\frac{\Delta}{D_e}+\ord(\Delta^2).
 \label{eq:slow}
\end{equation}
Since $t_{\rm cr}<1$ at fixed $c<1$, both maximum loads are
$tk_0$ for sufficiently small $\Delta$.
At the switch, $\pstar=\ord(\Delta^2)$ and the slope
$f_{\mathrm B}'(0)=t/(t-c)$ stays finite in this limit. The
pump contribution in B is therefore of order $\Delta^2$,
whereas $tk^*$ is of order $\Delta$. Equation~\eqref{eq:localpath}
then gives
\begin{equation}
 \lim_{t\uparrow1}\frac{y_\times^X}{y_X^*}=\frac12,
 \qquad X=\mathrm B,\mathrm C.
 \label{eq:slowratio}
\end{equation}
Here $k^*\le k\le k_0$ and $0\le p\le\pstar$ on the larger-draw
branch. The entropy currents of each machine thus vanish.
By Eq.~\eqref{eq:param-a}, $\lambda\to1$ for each active machine,
so Eq.~\eqref{eq:contacts} gives $n\to0$ with both contact
fractions bounded away from zero. Thus all reduced contact times diverge.
The branch occupies half the limiting range of relative loads
although the absolute load vanishes at fixed $S$.
An analogous limit occurs in the area optimization of
Ref.~\cite{ChenAndresen1995}. For equal effective heat transfer
coefficients their Eq.~(29) gives a ratio
$1/(1+\sqrt{T_h/T_m})$ between the heating rate per unit
area at the engine's maximum-power point and the largest
attainable rate per unit area.
Equation~\eqref{eq:slowratio} applies to B and C at any
fixed positive LD parameters.

At fixed $c$ the limit $t\uparrow1$ lies on the warmer side
of the transition in B. To reach both sides with long contacts,
let $\Delta_c=1-c\downarrow0$ and $t=1-\omega\Delta_c$,
keeping $\alpha,s_e,s_p$ fixed. Vary $\omega$ in a closed
subinterval of $(0,1)$ containing $1/2$ in its interior.
Equation~\eqref{eq:tcrit} gives
\begin{equation}
 t_{\rm cr}=1-\tfrac12\Delta_c+\ord(\Delta_c^2).
 \label{eq:slowcrit}
\end{equation}
Thus the interval straddles the threshold for sufficiently small
$\Delta_c$. By Eqs.~\eqref{eq:pstar} and \eqref{eq:slow},
$k\le k_0=\ord(\Delta_c)$ and $p\le\pstar=\ord(\Delta_c^2)$.
Although the pump Carnot COP now diverges, it bounds the
rejected entropy current by
\begin{equation}
 v_p=\frac{m}{t}\le\frac{p}{t-c}
 =\frac{p}{(1-\omega)\Delta_c}=\ord(\Delta_c).
 \label{eq:slowvp}
\end{equation}
Hence $k$ and $v_p/\alpha$ vanish uniformly in $\omega$.
On each active machine's boundary, Eq.~\eqref{eq:param-a}
gives $\lambda\to1$. In Eq.~\eqref{eq:contacts}, $n\to0$
while $v$ and $1-v$ remain bounded away from zero. Thus
both reduced contact times diverge on either side of the
threshold. This argument
does not require the expansions at fixed $c$ to hold uniformly
as $c\to1$. For a physical device the dimensional contact times
must still be compared with the relaxation times of the working
substance.

Finite adiabatic times and dissipation modify the work rate
\cite{Wang2012Adiabats,Hu2013,Plata2020}. Heat leakage changes
the heat balance and the benefit of long cycles
\cite{Izumida2015,Ye2025}. A constraint on the heat exchanger area or total cost \cite{ChenPump2005,Kodal2000} can change the accessible
currents when reservoirs are reassigned. The comparison in
Sec.~\ref{sec:ranking} would then need to be repeated.

\subsection{Beyond mean power matching}

Our comparison requires lossless transfer of work between
independently controlled machines. A lossy work buffer reduces
the pump input. A finite buffer can constrain the time profiles
even without losses. Power fluctuations in steady and cyclic
engines \cite{Pietzonka2018,Holubec2014,Holubec2018Cycle} motivate
constraining the probability of exhausting the buffer.
For coupled Brownian machines \cite{QiFridge2022,QiConductance2024}
and autonomous quantum absorption machines
\cite{Linden2010,Mitchison2019}, the dynamics may preclude
independent control of the two currents. Quantum cooling bounds
\cite{Correa2013} and trapped-ion experiments \cite{Maslennikov2019}
raise a related question for systems with no separate work
buffer. Which heat currents remain independently adjustable
at a prescribed load? Their attainable range would determine
whether a comparison of the kind made here is possible.

\section*{Data Availability}
The data are available from the authors upon reasonable request.

\begin{acknowledgments}
ZL thanks Viktor Holubec for comments on the first version of this manuscript and valuable discussions, with Claude used to assist in preparing the comments. GPT-6.3 Astra Pro was used in the second version to assist with mathematical exploration and verification, computational consistency checks, and manuscript revision. DeepSeek-V4.1-Flash/Pro was used to cross-check mathematical arguments. The authors take full responsibility for the content.

ZL acknowledges support from the Special Project for Cultivating Early-Career
Youth Talents in Science and Technology of Jiangxi Province (Grant No.
20244BCE52030) and the Research Startup Foundation for PhD Graduates of
Jiangxi Normal University (Grant No. 12023513).
\end{acknowledgments}

\appendix
\section{Optimization without a monotone cold uptake}\label{app:general}

Suppose the HP outputs at input $p$ fill $[p,f(p)]$, but $R=f-p$
need not increase. In B the load equation gives $q=y+p-m$.
Intersecting the two machines' feasible intervals yields
\begin{subequations}\label{eq:MBmin}
\begin{align}
 a_y(p)&=\max\{q_-(p),y-R(p)\}, \label{eq:MBmin-a}\\
 b_y(p)&=\min\{q_+(p),y\}, \label{eq:MBmin-b}\\
 d_{\mathrm{B},\min}(y)&=\min_{\substack{0\le p\le\pstar\\a_y(p)\le b_y(p)}}a_y(p). \label{eq:MBmin-c}
\end{align}
\end{subequations}
The upper bound $q\le y$ follows from $m\ge p$. Merely requiring
$m\ge0$ would allow negative heat uptake by the HP.
In C the HE draw is fixed at $q=y+p$, and saturating the HP always
minimizes $d$ at that $p$. Hence
\begin{equation}
 d_{\mathrm{C},\min}(y)=y-
 \max_{\substack{0\le p\le\pstar\\q_-(p)\le y+p\le q_+(p)}}R(p).
 \label{eq:MC}
\end{equation}
For either configuration the search must include the endpoints
of every feasible interval. A stationary point of $R$ or a crossing
of the two terms in $a_y$ contributes only when feasible.

For example, take a local COP law $\hpmax(m)=\ep_0-\gamma m$
with $\ep_0>1$, $\gamma>0$, and $0\le m\le(\ep_0-1)/\gamma$.
Within this range $f'=\hpmax^2/\ep_0$ and $R'$ changes sign at
$\hpmax=\sqrt{\ep_0}$. This example illustrates why the monotonicity
of the HP COP alone cannot select the optimal root. For LD contacts,
Eq.~\eqref{eq:fcurv-a} rules out this complication.

\section{Completeness of the LD boundary}\label{app:curvature}

Set $A_0=\sqrt a$, $B_0=\sqrt b$, $u=\sqrt\lambda$,
and $w_0=A_0+B_0u$.
Direct differentiation of Eq.~\eqref{eq:support} gives
{\thickmuskip=3mu\medmuskip=2mu
\begin{equation}
 H''(\lambda)=
 \frac{4A_0^2u^3+A_0B_0(u^4+6u^2+1)+4B_0^2u}
 {8u^3 w_0^4}>0 .
 \label{eq:hpp}
\end{equation}
}
As $\lambda$ increases from zero to one, $-H'$ decreases continuously
from infinity to zero. The maximizing contacts in Eq.~\eqref{eq:contacts}
give positive absorbed current, so the supporting line touches an
admissible point for each $x>0$. In particular
$\lim_{x\to\infty}\mathcal G_{a,b}(x)=1/(4a)$ and
$\mathcal G_{a,b}''(0)=-2(\sqrt a+\sqrt b)^2$.

To see that there are no gaps below the optimum, fix $x>0$ in
Eq.~\eqref{eq:currents}. Then $v=1-bn^2/(x-n)$.
Before imposing $z\ge0$, the condition $0<v<1$ gives
$0<n<n_{\rm end}$, where $n_{\rm end}$ is the positive root of
$n+bn^2=x$. On this interval $v$ decreases continuously from one
to zero. Starting at the maximizing $n$ and moving towards
$n_{\rm end}$, $z=n-an^2/v$ reaches zero before tending to
$-\infty$. Stopping at the first zero realizes every intermediate
nonnegative current. This proves the interval statements used in
Secs.~\ref{sec:engine} and \ref{sec:pump}.

For comparison with a direct stationarity calculation, let
$u_+=u_{j,+}$ and $u_-=u_{j,-}$. Eliminating $\lambda$ from
Eq.~\eqref{eq:contacts} gives, on the respective boundaries,
\begin{subequations}\label{eq:contacttimes}
\begin{align}
 u_+&=1+\sqrt{1+2u_-+u_-^2/s_e} &&(\mathrm{HE}), \label{eq:contacttimes-a}\\
 u_-&=s_p+\sqrt{s_p^2+2s_pu_++s_pu_+^2} &&(\mathrm{HP}). \label{eq:contacttimes-b}
\end{align}
\end{subequations}
These relations select the physical stationary solutions. In
particular $u_+=u_-+2$ for $s_e=1$ and $u_-=u_++2$ for $s_p=1$.
For arbitrary positive ratios the scalar parametrization in
Eq.~\eqref{eq:param-a} avoids the need to choose between polynomial roots.

\section{Small-load comparison}\label{app:small}

In the notation of Sec.~\ref{sec:ranking}, define $a_0=(t-c)/(1-c)$,
$b_0=1-a_0$, $D_e=(1+\sqrt{s_e})^2$, and
$D_p=(1+\sqrt{s_p})^2/\alpha$. Equation~\eqref{eq:hpp} implies
$g(k)=k-D_e k^2+\ord(k^3)$ and
$H_p(v_p)=v_p-D_p v_p^2+\ord(v_p^3)$.
On the optimal branches the dimensionless entropy production
$\dot S_{\rm tot}/I_e$ is the sum $k-g(k)+v_p-H_p(v_p)$.
At leading order the two work rates match with
\begin{equation}
 (k,v_p)=
 \begin{cases}
 L(a_0,1)+\ord(L^2), &\mathrm{A},\\
 L(a_0,b_0)+\ord(L^2), &\mathrm{B},\\
 L(1,b_0)+\ord(L^2), &\mathrm{C}.
 \end{cases}
 \label{eq:smallrates}
\end{equation}
Inserting these rates into Eq.~\eqref{eq:entropy} gives the minimum
net draws
\begin{subequations}\label{eq:small}
\begin{gather}
 d_{X,\min}=a_0L+\frac{c}{1-c}\mathcal D_X L^2+\ord(L^3), \label{eq:small-a}\\
 \mathcal D_{\mathrm{A}}=D_e a_0^2+D_p,\qquad
 \mathcal D_{\mathrm{B}}=D_e a_0^2+D_p b_0^2, \label{eq:small-b}\\
 \mathcal D_{\mathrm{C}}=D_e+D_p b_0^2 . \label{eq:small-c}
\end{gather}
\end{subequations}
For $c=1/2$, $t=3/4$, and unit LD parameters, $a_0=b_0=1/2$ and
$D_e=D_p=4$. Thus A and C agree through second order in their net
draws. In general
$\mathcal D_{\mathrm{A}}-\mathcal D_{\mathrm{C}}=D_p(1-b_0^2)-D_e(1-a_0^2)$.
Since $D_p$ is inversely proportional to $\alpha$, varying that
ratio can reverse the ordering at small loads.

\section{Local expansion at a smooth maximum}\label{app:lemma}

Let $Y(\bm x)$ be a $C^3$ load function with a nondegenerate interior
maximum $Y^*>0$ at $\bm x^*$, and let $Z(\bm x)$ be a $C^2$
performance measure. Write $\bm A=-\nabla^2Y(\bm x^*)$ for the positive
definite curvature matrix and $\bm b=\nabla Z(\bm x^*)\ne0$.
For $\bm u=\bm x-\bm x^*$ and $\delta=1-Y/Y^*$, Taylor expansion gives
\begin{subequations}\label{eq:localexp}
\begin{align}
 Y^*\delta&=\tfrac12\bm u^\top\bm A\bm u+\ord(\|\bm u\|^3), \label{eq:localexp-a}\\
 Z-Z^*&=\bm b^\top\bm u+\ord(\|\bm u\|^2), \label{eq:localexp-b}
\end{align}
\end{subequations}
where $Z^*=Z(\bm x^*)$. Equation~\eqref{eq:localexp-a} implies
$\|\bm u\|=\ord(\sqrt{\delta})$ locally. Maximizing the linear term
on the resulting ellipsoid, with the optimizing direction proportional
to $\bm A^{-1}\bm b$, yields the local optimum
\begin{equation}
 Z_{\rm opt}-Z^*=
 \sqrt{2Y^*\,\bm b^\top\bm A^{-1}\bm b}\,\sqrt{\delta}
 +\ord(\delta).
 \label{eq:lemma}
\end{equation}
For smooth regular equality constraints one can use local coordinates
on the constraint manifold. A global statement requires excluding
competing maxima or comparing their contributions. At an endpoint one
must also check which displacements are admissible, as in
Eq.~\eqref{eq:root}.

\section{Time sharing among complete cycles}\label{app:average}
\subsection{Fixed reservoir connections}

Each machine may vary its contact times from cycle to cycle
at fixed path, parameters, and reservoirs. Neglect switching
costs and memory. Assume that mean currents exist and that
incomplete cycles contribute negligibly in the long-time limit.
For each machine, the mean is a limit of convex combinations
weighted by cycle durations, with zero currents during idle
periods. The two machines can have different weights. By
Sec.~\ref{sec:convex}, each mean is attainable with one pair
of contact times or as a limit. The load, net draw, and power
balance are linear in the currents. Thus time sharing cannot
raise the optimal COP even if work balances only on average.
The engine efficiency is total work divided by total intake.

\subsection{Reassigning reservoirs}
\label{sec:reroute}

We now relax the restriction to a single reservoir connection
in Sec.~\ref{sec:ranking}.
Each complete engine cycle absorbs from $T_h$ and rejects to $T_m$
or $T_c$. Each pump cycle absorbs from $T_c$ and rejects to $T_m$
or $T_h$. Allow free reassignment between cycles, retaining the
same entropy scales and dissipation ratios. No heat may bypass
the machines. This relaxation includes time sharing among A, B,
and C. Physical costs of reconnecting a device are outside it.

Write $Q,K$ for the time-averaged absorbed and rejected HE
entropy currents in units of $I_e$, and $Z,V$ for those of the
HP. Let $K_c$ be the part of $K$ delivered to $T_c$ and $V_h$
the part of $V$ delivered to $T_h$, all with the same normalization.
Concavity and time weighting give $Q\le g(K)$, $Z\le H_p(V)$.
With $L=y/t$ as in Sec.~\ref{sec:ranking}, energy
conservation and mean power balance give
\begin{subequations}\label{eq:change}
\begin{align}
 L&=K-K_c+V-V_h, \label{eq:change-a}\\
 d&=Q-V_h=tL-c(Z-K_c). \label{eq:change-b}
\end{align}
\end{subequations}
For $d>tL$ the COP is below unity, so B is better wherever
feasible. Otherwise $0<d\le tL$, where positivity follows
from Eq.~\eqref{eq:entropy}. Thus $K>V_h$ and $V\ge Z\ge K_c$.
Set $x=K-V_h$, so $0<x\le L$ and $L-x=V-K_c$. Since
$g'$ and $H_p'$ are less than one at positive arguments,
\begin{subequations}\label{eq:mixed}
\begin{align}
 d&\le g(K)-V_h\le g(x), \label{eq:mixed-a}\\
 tL-d&\le c[H_p(V)-K_c]\le cH_p(L-x). \label{eq:mixed-b}
\end{align}
\end{subequations}
Hence $\Phi_L(x)\ge0$. A root $x'\le x$ yields a B point with
$d_{\mathrm{B}}=tL-cH_p(L-x')\le d$. If $K_c>0$ or $V_h>0$, then
$\Phi_L(x)>0$, one can choose $x'<x$, and $d_{\mathrm{B}}<d$. Thus
no such mixture improves on B at a common load. The proof uses
the invariance of the entropy boundaries under reassignment.

\AtBeginEnvironment{thebibliography}{\let\emph\textup\interlinepenalty=10000\spaceskip=3pt plus 3pt minus 1pt}
\bibliography{references}
\end{document}